\documentclass{article}

\usepackage{arxiv}

\usepackage[utf8]{inputenc}
\usepackage[T1]{fontenc}
\usepackage{amsmath}
\usepackage{amssymb}
\usepackage{graphicx}
\usepackage{natbib}
\setcitestyle{round}
\usepackage{doi}
\usepackage{microtype}
\usepackage{hyperref}
\usepackage{cleveref}

\renewcommand{\headeright}{Research Paper}
\renewcommand{\undertitle}{Research Paper}
\renewcommand{\shorttitle}{The Betz Limit as an Artifact of an Unjustified Assumption}

\title{The Betz Limit as an Artifact of an Unjustified Assumption in Momentum Theory}

\author{%
  \href{https://orcid.org/0000-0001-6232-690}{\includegraphics[scale=0.06]{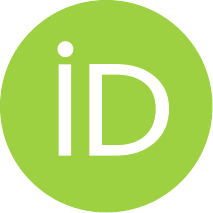}\hspace{1mm}Hao~Guo}\thanks{Corresponding author.} \\
  Canalis Magnus Laboratory (C.M. Lab) \\
  Beijing, China \\
  \texttt{guoh19@proton.me}
}

\graphicspath{{figures/}{./}}

\hypersetup{%
  colorlinks = true,
  urlcolor   = blue,
  citecolor  = black,
  pdftitle={The Betz Limit as an Artifact of an Unjustified Assumption in Momentum Theory},
  pdfauthor={Hao Guo},
  pdfkeywords={Wind energy, Momentum theory, Betz limit, Pressure balance, Conservation laws, Wind turbine aerodynamics}
}

\begin{document}

\maketitle

\begin{abstract}
  Through a rigorous derivation, this paper shows that the Betz limit of the classical wind-energy momentum method---here termed Global Pressure-Balanced (GPB) momentum theory---is not a genuine physical result but a direct artifact of an unjustified assumption. This assumption imposes global pressure balance on the control volume and, in effect, defines a special virtual turbine: the strict-sense Betz machine. The Betz limit is merely an artificial upper bound for this virtual turbine and does not constitute a general or physically meaningful limit for real turbines. Applying GPB directly to real flows leads to a violation of momentum conservation. By relaxing this restriction, generalized Betz machines can be constructed straightforwardly, achieving power coefficients above the Betz limit. This paper further develops a more consistent framework, the Strictly Conservation-Preserving Momentum Theory (SCP), which can incorporate measured data or numerical simulation results to enable more accurate aerodynamic analysis of wind turbines.
\end{abstract}


\section{Introduction}

In the field of wind energy utilization, most wind turbine design methods are built on momentum theory, or the momentum method. The most representative example is the blade element momentum theory (BEM), on which load simulation software such as Bladed is based. The classical wind energy momentum method forms the core of almost all aerodynamic design methods currently used in the industry and directly yields the well-known Betz limit for wind energy conversion efficiency, $16/27 \approx 0.593$.

However, upon re-examining this foundational theory, the author finds through derivation that its traditional treatment contains a fundamental defect. This defect renders the framework internally inconsistent and even undermines the practical significance of the Betz limit.

\section{Spatial Configuration and Physical Process}

\begin{figure}[htbp]
  \centering
  \includegraphics[width=0.8\textwidth]{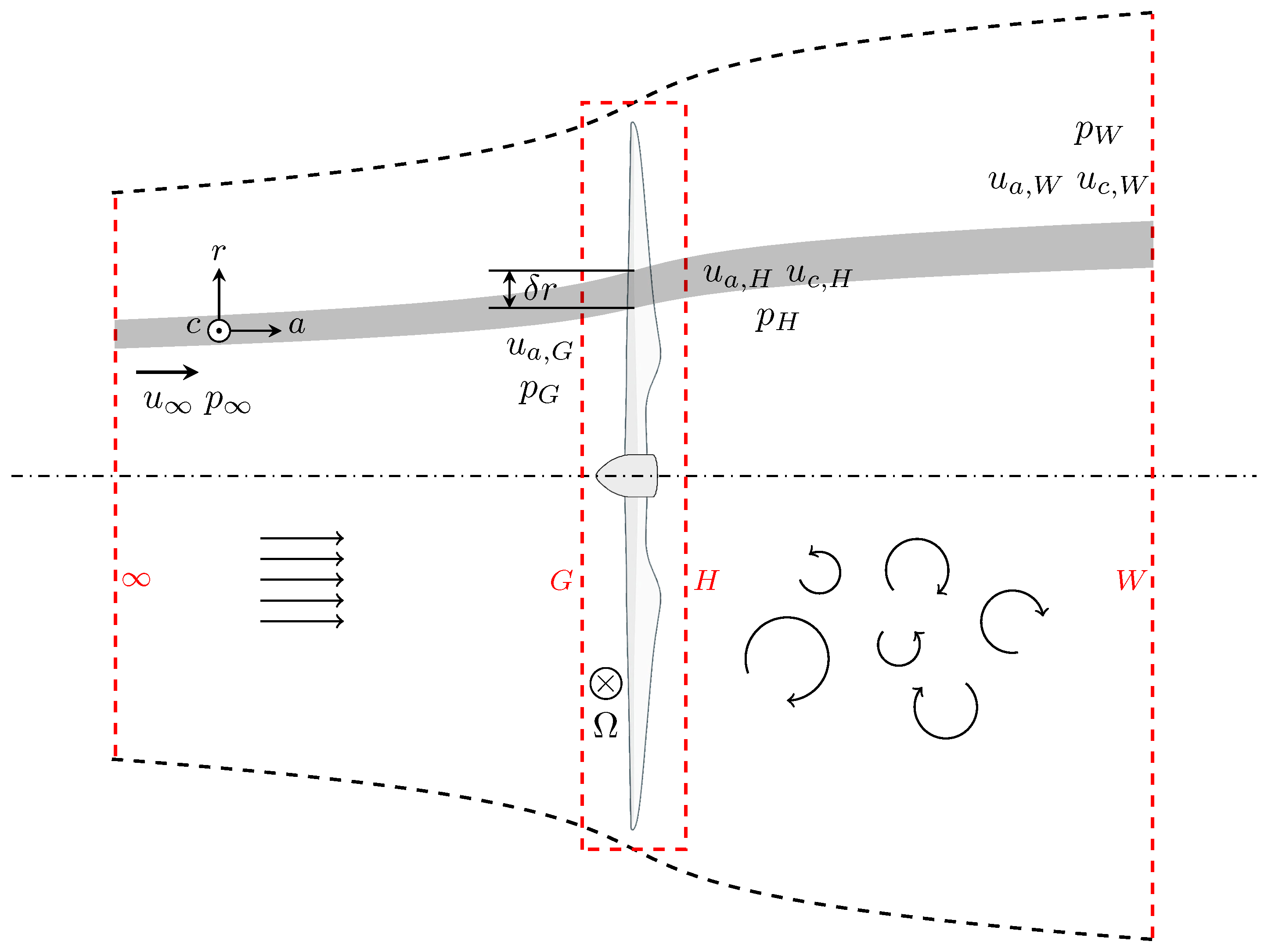}
  \caption{Schematic of the classical wind-turbine flow process considered in this study. The airflow passes through the rotor and converts its mechanical energy into output shaft work.}
  \label{fig:flow}
\end{figure}

We consider the classical process shown in Figure~\ref{fig:flow}: an airflow passes through a wind turbine and converts its mechanical energy (kinetic energy and pressure/potential energy) into mechanical energy delivered as output shaft work.

\begin{quote}
Without loss of generality, the derivation is based on a one-dimensional model that considers only the streamwise velocity.
\end{quote}

In the wind energy momentum method, the process by which air flows through and drives the rotor is actually divided into two regions and three stages:

\begin{enumerate}
  \item Upstream region: the \textbf{reversible deceleration stage} ahead of the rotor (an isentropic stagnation process, with no energy loss in the airflow).
  \item Rotor section: the \textbf{actual work-extraction stage} across the rotor (a total-pressure jump, in which the flow velocity remains unchanged but the energy decreases).
  \item Downstream region: the \textbf{reversible deceleration stage} behind the rotor (an isentropic stagnation process, with no energy loss in the airflow).
\end{enumerate}

\begin{quote}
The total pressure decreases continuously as the airflow actually passes through the rotor. The total-pressure step in the simplified model arises because the rotor is treated as a zero-thickness section.

The far wake of a real turbine suffers losses due to viscosity, but this does not affect the validity of momentum theory in the near-field region before those losses develop.
\end{quote}

According to the \textbf{momentum theorem} (essentially Newton's second law for a control volume), the momentum equations for the three stages can be written as
\begin{align}
  \rho u_a A (u_a - u_\infty) &= p_\infty A_\infty + F_{p,1} - p_G A, \label{eq:mom-stage1}\\
  0 &= -T + p_G A - p_H A, \label{eq:mom-stage2}\\
  \rho u_a A (u_W - u_a) &= p_H A + F_{p,2} - p_W A_W. \label{eq:mom-stage3}
\end{align}

Superimposing the momentum equations for the three stages yields the global momentum equation:
\begin{equation}
  \rho u_a A (u_W - u_\infty) = -T + p_\infty A_\infty + F_p - p_W A_W,
  \label{eq:global-momentum}
\end{equation}
where $F_p = F_{p,1} + F_{p,2}$. Here $F_p$ denotes the force acting on the lateral surface of the control volume, i.e., the resultant force exerted on the flow inside the control volume by the fluid outside through the non-uniform pressure distribution at the lateral boundary of the control volume shown in Figure~\ref{fig:flow}. $F_{p,1}$ is the resultant lateral-wall pressure force on the upstream part (stage 1), and $F_{p,2}$ is the corresponding resultant force on the downstream part (stage 3). Detailed discussion and a method of calculation are given in Appendix~A.

\begin{quote}
The above momentum equations also hold in three dimensions; it suffices to describe streamwise momentum conservation.
\end{quote}

Next, consider \textbf{energy conservation}. Introducing the stagnation pressure (total pressure), the energy-conservation relations for stages 1 and 3 are essentially described by Bernoulli's equation:
\begin{align}
  p_\infty^0 &= p_\infty + \frac{1}{2}\rho u_\infty^2 = p_G + \frac{1}{2}\rho u_a^2, \label{eq:energy-up}\\
  p_W^0 &= p_W + \frac{1}{2}\rho u_W^2 = p_H + \frac{1}{2}\rho u_a^2. \label{eq:energy-down}
\end{align}

Clearly, although the pressure and velocity of the airflow vary continuously, using total pressure as the energy indicator shows that energy is reduced (transferred) only when the flow passes through the rotor. Then, from the stage-2 momentum equation,
\begin{equation}
  \frac{T}{A} = p_G - p_H = p_\infty^0 - p_W^0
    = (p_\infty - p_W) + \frac{1}{2}\rho\left(u_\infty^2 - u_W^2\right).
  \label{eq:pressure-drop}
\end{equation}
That is, the total-pressure loss of the airflow as it does work against the rotor thrust is the energy source of wind power generation. This lost energy is converted into the mechanical energy output by the wind turbine.

For convenience of derivation, the following \textbf{area ratios} are defined using the \textbf{continuity equation}:
\begin{align}
  k_{12} &= \frac{A_\infty}{A} = \frac{u_a}{u_\infty} = 1 - a = \frac{1}{k_{21}}, \label{eq:k12}\\
  k_{23} &= \frac{A}{A_W} = \frac{u_W}{u_a} = \frac{1}{k_{32}}, \label{eq:k23}\\
  k_{13} &= \frac{A_\infty}{A_W} = \frac{u_W}{u_\infty} = k_{12} k_{23}. \label{eq:k13}
\end{align}

\section{Equation System and Free Variables}

For this typical wind energy conversion process, we now identify the numbers of \textbf{independent variables and independent equations}. There are \textbf{five} fully independent equations in total: the momentum equations \eqref{eq:mom-stage1}--\eqref{eq:mom-stage3} and the energy equations \eqref{eq:energy-up}--\eqref{eq:energy-down}. These equations involve 14 variables in total. It is customary to take $\rho, A, u_\infty, p_\infty$ as known, leaving the following 10 variables:
\[
\begin{gathered}
  u_a,\ u_W,\\
  p_W,\ p_G,\ p_H,\\
  T,\ F_{p,1},\ F_{p,2},\\
  A_\infty,\ A_W.
\end{gathered}
\]

Continuity-based relations such as \eqref{eq:k12}--\eqref{eq:k23} can be introduced to increase the number of independent equations to seven. However, introducing continuity in this way merely allows $A_\infty$ and $A_W$ to be calculated from the existing variables. Therefore, one may still regard the number of independent equations as five and reduce the number of independent variables to \textbf{eight}:
\[
\begin{gathered}
  u_a,\ u_W,\\
  p_W,\ p_G,\ p_H,\\
  T,\ F_{p,1},\ F_{p,2}.
\end{gathered}
\]

The resulting system of equations is
\begin{align}
  \rho u_a A (u_a - u_\infty) - p_\infty A_\infty - F_{p,1} + p_G A &= 0, \label{eq:system-1}\\
  T - p_G A + p_H A &= 0, \label{eq:system-2}\\
  \rho u_a A (u_W - u_a) - p_H A - F_{p,2} + p_W A_W &= 0, \label{eq:system-3}\\
  p_\infty + \frac{1}{2}\rho u_\infty^2 - p_G - \frac{1}{2}\rho u_a^2 &= 0, \label{eq:system-4}\\
  p_W + \frac{1}{2}\rho u_W^2 - p_H - \frac{1}{2}\rho u_a^2 &= 0. \label{eq:system-5}
\end{align}

This is a nonlinear algebraic system derived entirely from mass, momentum, and energy conservation; no new assumptions have been introduced. Five equations for eight unknowns mean that three additional independent equations are required to close the system. For a nonlinear algebraic system, under the local full-rank assumption ($\operatorname{rank}=5$), the local dimension of the solution set is $8-5=3$. That is, there are locally three free variables, the solutions form a three-dimensional family, and the remaining five quantities are determined by the system. For example, if $u_a, F_{p,1}, F_{p,2}$ are chosen as the free variables, the functional dependencies of the following quantities can be written as
\begin{align}
  T &= f(u_a, F_{p,1}, F_{p,2}), \label{eq:T-free}\\
  P = T u_a &= f(u_a, F_{p,1}, F_{p,2}), \label{eq:P-free}\\
  C_p = \frac{T u_a}{\frac{1}{2}\rho u_\infty^3 A} &= f(u_a, F_{p,1}, F_{p,2}). \label{eq:Cp-free}
\end{align}
That is, the aerodynamic thrust, output power, and wind energy utilization coefficient of the rotor can be calculated only after the values of three free variables are specified. Of course, other variables can also be chosen as the free variables and the remaining variables determined by the system, for example,
\begin{equation}
  u_a = f(T, F_{p,1}, F_{p,2}).
  \label{eq:ua-free}
\end{equation}

\section{Choice of Closure for the Equation System}

Can a new mechanism then be introduced to model the lateral pressure compensation $F_p$, providing one more equation to close the nonlinear system? The answer is no. From the derivation and discussion in Appendix~A, \textbf{there is no physical mechanism for the lateral pressure compensation other than the three conservation laws of mass, momentum, and energy}. It is by nature the macroscopic equivalent effect of the pressure distribution on the control-volume boundary; objectively, there is no other object that can be modelled. Because any additional modelling expression is in essence an artificially imposed constraint that violates the actual physics, we not only cannot but also should not impose new constraints on $F_{p,1}$ and $F_{p,2}$. Once an extra constraint is forcibly imposed on the pressure compensation, momentum conservation is violated.

If no new physical law is available as a basis for constraining the lateral pressure compensation, how does the physical world arrive at a unique state? \textbf{Returning to the physical nature of fluid flow, the constraint that actually needs to be added is the relation for the aerodynamic thrust of the rotor.} The aerodynamic thrust of a real wind turbine is generated by specific blades/airfoils; at the mechanistic level it depends only on the geometric configuration and the local flow parameters. That is, for a given wind turbine there exists a relation
\begin{equation}
  T = \mathcal{F}\!\left[
    C_{\mathrm{geo}};\,\left.\boldsymbol{\Phi}\right|_{\Omega_{\mathrm{loc}}}
  \right],
  \label{eq:thrust-functional}
\end{equation}
where the functional contains $\left.\boldsymbol{\Phi}\right|_{\Omega_{\mathrm{loc}}}$, which represents the composite state-field parameters on the local region $\Omega_{\mathrm{loc}}$ (the complete flow-field distribution including velocity, pressure, and other fields):
\begin{equation}
  \boldsymbol{\Phi}(\mathbf{x}) :=
    \left[\mathbf{u}(\mathbf{x}),\,p(\mathbf{x}),\,\rho(\mathbf{x}),\,\dots\right]^{\mathsf{T}},
    \qquad \mathbf{x}\in\Omega_{\mathrm{loc}}.
  \label{eq:state-field}
\end{equation}

The above expression shows that the thrust generated by a wind turbine is directly determined by the local flow field and geometric configuration. \textbf{As long as the geometric structure and the local flow field are the same, the magnitude of the thrust $T$ is fully determined, regardless of the far-field wind speed or pressure.} A change in the latter can alter the thrust only by changing the local flow field (disturbances are transmitted through the pressure Poisson equation). Qualitatively, if other parameters such as density are known and vary little, we can characterize the local flow field by $u_a$ and obtain a simplified functional relation
\begin{equation}
  T = f(C_{\mathrm{geo}}, u_a).
  \label{eq:thrust-local}
\end{equation}

For a turbine of a specific configuration, it suffices to obtain a fitted correlation $T=f(u_a)$ from experimental measurements to close the nonlinear system \textbf{while strictly respecting physical conservation}. The reason the above expression does not use dimensionless parameters such as $C_T$ or $k_{12}$ is that there is no evidence that this relation can necessarily be normalized by the far-field velocity $u_\infty$. Strictly speaking, pure normalization of thrust relations obtained under different operating conditions is feasible as a data-processing step, but there is no guarantee that the normalized fitted functions coincide or lie close to one another. According to the basic principles of dimensional analysis, the relevant dimensionless number should also take the form of a local Reynolds number rather than the ratio of near-field to far-field velocities. Therefore, the above formula uses $T$ and $u_a$ to represent the general relation.

At the global level, the number of independent variables for the control volume is now reduced to $8-6=2$; after $u_a$ is specified, one free variable still remains. However, this additional free variable exists only in stage 3 (the downstream region); stages 1 and 2 are fully closed once $u_a$ is given. The equations and variables for each stage are as follows:

\begin{itemize}
  \item Stage 1: the unknowns are $u_a, F_{p,1}, p_G$; the governing equations are the upstream momentum and energy equations, with only one free variable. If $u_a$ or $k_{12}$ is selected as the free variable, the upstream state is completely determined once a specific $u_a$ is given.
  \item Stage 2: the unknowns additionally include $p_H, T$; the governing equations additionally include the stage-2 momentum equation and $T=f(u_a)$. The number of free variables remains one, and we keep $u_a$ as in stage 1. Similarly, once $u_a$ is determined, the states of stages 1 and 2 are completely determined.
  \item Stage 3: the unknowns additionally include $p_W, u_W, F_{p,2}$; the governing equations additionally include the stage-3 momentum and energy equations. At this point \textbf{one additional free variable appears}. This new degree of freedom affects only the newly added variables of stage 3 and does not affect the variables of stages 1 and 2.
\end{itemize}

This additional free variable in stage 3 likewise neither needs nor should be constrained by an extra equation from a global perspective. First, the only physical quantity in stage 3 that truly couples to or influences stage 2 is the downstream total pressure $p_W^0$; as long as the total pressure remains unchanged, the specific value of $u_W$ does not affect the upstream thrust at all. So far, we have not introduced any theory beyond the three conservation laws to restrict the value of this so-called wake velocity, nor have we specified the streamwise location downstream to which $u_W$ corresponds. In fact, \textbf{$u_W$ is the velocity corresponding to the hypothetical state in which the static pressure has recovered to $p_W$ at the same location while the total pressure $p_W^0$ is held constant}. The two are in one-to-one correspondence; while the state of stage 2 upstream (especially the thrust) remains unchanged, infinitely many combinations of values still exist.

From the standpoint of engineering practice, assuming a fixed wake velocity or wake pressure is equally unreasonable. Owing to fluid entrainment in the wake of a real rotor, the region over which static pressure can recover downstream while total pressure remains constant is not large; the flow soon enters a strongly unsteady regime dominated by large-scale coherent structures. For a turbine operating in the atmospheric flow, both the pressure and wind speed in the far wake should gradually recover to the level of the surrounding atmospheric flow, rather than the static pressure continuously increasing while the velocity continuously decreases. Therefore, in wind farm power calculations, the velocity deficit and recovery in the wake region are mainly computed using wake models, which often take $u_\infty$ or $u_a$ directly as input.

From the above analysis, we actually cannot determine the level to which the wake pressure can recover in the region where total pressure remains constant downstream. In the analysis, we merely assume that if the static pressure recovers to a certain value, a corresponding wake velocity will be obtained. This is the essence of stage 3 in the momentum method. We may therefore call stage 3 a \textbf{virtual total-pressure-conserving wake}; it represents the flow evolution that would occur if total pressure were held constant while the pressure gradually recovered to a specified value.

At this point, by deriving strictly from the conservation equations without introducing non-physical additional assumptions, we have obtained a momentum method that accurately describes the real physical picture. The above process already reveals clear differences between the momentum method established in this paper and the widely used wind energy momentum method. Next, we analyze why the latter is fundamentally conservation-breaking and why the Betz limit derived from it is merely a product of unreasonable assumptions. For clarity, the classical momentum method currently widely used in wind energy is referred to as the \textbf{Global Pressure-Balanced Momentum Theory (GPB)}, which yields the well-known Betz limit $16/27$. The momentum method derived in this paper strictly from the three conservation laws is referred to as the \textbf{Strictly Conservation-Preserving Momentum Theory (SCP)}.

Now we summarize the main conclusions obtained in establishing SCP:

\begin{enumerate}
  \item For the rotor, the truly important incoming-flow parameter is the total pressure $p_\infty^0$, or more precisely the total pressure in the near-field region just ahead of the rotor. Once this total pressure is determined, the rotor operating velocity $u_a$ can be calculated from the near-field static pressure $p_G$.
  \item The rotor thrust is determined by the geometric structure of the rotor and the local flow state; that is, its magnitude depends only on the specific configuration and the operating condition.
  \item When the total pressure ahead of the rotor and the rotor thrust are known, the total pressure behind the rotor is fully determined. In this case, the downstream total-pressure-conserving wake cannot affect the upstream region regardless of how it develops, and the $u_W$ corresponding to different levels of static-pressure recovery does not change $T$ or $u_a$.
\end{enumerate}

It will be shown below that the GPB momentum method introduces unreasonable assumptions that violate points 2 and 3 precisely because it neglects the lateral pressure compensation, leading to the occurrence of momentum-conservation violation.

\section{Momentum-Conservation Violation and the Betz Machine}

Next, we discuss why the classical momentum theory GPB introduces unreasonable assumptions and analyze the consequences. Introductions to the GPB momentum method can be found in most wind energy monographs; their derivations are broadly similar and all eventually lead to a global momentum equation identical or equivalent to
\begin{equation}
  \rho u_a A (u_W - u_\infty) = -T.
  \label{eq:gpb-global}
\end{equation}

Comparing this with the global momentum equation \eqref{eq:global-momentum} of SCP derived above, we find that the momentum equation obtained by GPB is \textbf{conservation-breaking}. The lateral pressure compensation and the pressure actions at the upstream and downstream far-field boundaries are completely neglected, which means that GPB essentially imposes the following assumption/constraint:
\begin{equation}
  p_\infty A_\infty - p_W A_W + F_p \equiv 0.
  \label{eq:global-pressure-balance}
\end{equation}

From the perspective of fluid mechanics, this assumption is extremely aggressive; in engineering, one can hardly find a real flow approximation under which this identity holds. This identity forcibly requires that \textbf{all external forces on every interface of the global control volume, comprising the two regions and three stages in which the rotor is situated, exactly cancel one another}. We refer to this as the \textbf{global pressure balance assumption}, which is also why this classical momentum method is called GPB. Clearly, because this global pressure balance assumption lacks support from theory or physical laws, forcing it on actual flows inevitably leads to momentum-conservation violation in the flow process. This seriously hinders experimental research and engineering corrections based on real measurement data in wind energy science: even if researchers or engineers obtain true data for some physical quantities (e.g., thrust or wind speed), they cannot accurately calculate unsolved quantities. Worse still, because this conservation violation is unrecognized, conservation-breaking methods are often mixed with CFD and other methods in the design and evaluation of wind turbines. Such internal inconsistency of the framework conceals the regularity of systematic biases and introduces large random errors, ultimately making it impossible to clearly identify the source of error even when measured power generation data are found to deviate markedly from predictions.

Here, one point deserves attention: the pressure balance assumption in Eq.~\eqref{eq:global-pressure-balance} actually only stipulates that the sum of the streamwise pressure action and the lateral pressure compensation is zero. In conventional derivations of GPB, however, one usually additionally assumes $p_W=p_\infty$ and then attributes all observed discrepancies in engineering practice to the unreasonableness of this assumption: it is argued that the wake pressure actually suffers a loss and cannot recover to the free-stream pressure, thereby causing the prediction bias of the theoretical model. Below, we explain why this logic is completely wrong. The defect of GPB arises from conservation violation caused by the systematic neglect of pressure actions, not merely from an unreasonable assumed value of one pressure. If the conservation-breaking character of GPB is left unchanged, then according to GPB theory one would even find that a wake pressure that fails to reach the free-stream pressure is not a loss but can instead increase the limiting efficiency of the wind turbine. The author suspects that the earliest proponents of GPB did not actively assume global pressure balance, but simply ignored the existence of the lateral pressure compensation $F_p$, resulting in a theoretical model equivalent to that assumption. As shown in Appendix~A, the lateral pressure compensation appears not only in momentum conservation; its magnitude is also jointly constrained by mass and energy conservation. \textbf{As long as the streamwise cross-sectional area of the flow varies, it is impossible to satisfy mass, momentum, and energy conservation simultaneously without lateral pressure compensation.}

We find that one does not even need to write down the momentum or energy equations: the key conclusions of GPB can be obtained directly from this pressure balance assumption. Expanding Eq.~\eqref{eq:global-pressure-balance} gives
\begin{align}
  F_p + p_\infty A_\infty - p_W A_W
    &= p_\infty A + \frac{1}{2}\rho u_\infty^2 A (1-k_{12})^2 \nonumber\\
    &\quad - p_W A - \frac{1}{2}\rho u_\infty^2 A (k_{12}-k_{13})^2 \nonumber\\
    &= \frac{1}{2}\rho A \left[(u_\infty-u_a)^2-(u_a-u_W)^2\right] \equiv 0.
    \label{eq:balance-expansion}
\end{align}

Something interesting emerges: the above expression directly gives an important conclusion of the conventional conservation-breaking momentum theory, $u_\infty+u_W=2u_a$. This means that the GPB results are completely equivalent to this artificial assumption; we do not even need the conventional derivation, and can determine $u_W$ directly from the global balance relation. Moreover, a puzzling phenomenon appears: after GPB introduces this unreasonable assumption and further sets $p_W=p_\infty$, $u_W$ is no longer free but uniquely determined. Yet the method itself imposes no restriction on the location at which this velocity is defined. Which location does this unique value represent?

Compared with SCP, the actual changes made by GPB can be split into two steps:
\begin{enumerate}
  \item forcibly imposing global pressure balance;
  \item on that basis requiring $p_W$ to recover to $p_\infty$.
\end{enumerate}

If we apply GPB directly to a real wind turbine, then because the flow in the real environment satisfies Eq.~\eqref{eq:global-momentum}, the specific rotor structure gives $T$ at a given $u_a$, and the pressure compensation naturally takes a true value that is not identically zero according to the conservation requirements, the conservation-breaking Eq.~\eqref{eq:global-pressure-balance} does not hold. If Eq.~\eqref{eq:global-pressure-balance} is still to hold without conservation violation, then we cannot rely on different geometric configurations to produce the thrust; instead, we must construct a special turbine that produces thrust according to our requirements. In other words, the causal relation is reversed: the pressure compensation does not take a particular value so that the physical laws are satisfied at a specified thrust; rather, the thrust varies as needed so that the pressure compensation attains its target value. \textbf{This actually constructs a virtual turbine equipped with an automatic control logic that monitors the state of the flow field in real time and adjusts its output according to the local flow parameters, so that the global external forces on the control volume always cancel and the pressure balance is maintained at every instant.} We call this turbine a \textbf{Betz machine}. It will be shown below that \textbf{the so-called Betz limit of $16/27$ is merely the upper limit of this artificially constructed virtual Betz machine, not an efficiency upper bound for all turbines}.

To construct the Betz machine, GPB must additionally specify the wake pressure compared with the more general SCP. Unlike the decoupled state in SCP, where the wake pressure does not affect rotor thrust, the Betz machine must adjust its thrust according to different downstream flow parameters. For different $p_W$ and $u_W$, the size of the control volume actually changes; even for the same $u_a$, the thrust required to maintain global pressure balance differs. Therefore, the value of $p_W$ must be specified artificially so that only one Betz machine satisfies global balance. GPB specifies $p_W=p_\infty$; we call the virtual turbine satisfying this condition a Betz machine, or a \textbf{strict-sense Betz machine}; if the wake pressure takes another fixed value different from the free-stream pressure, the corresponding virtual turbine is called a \textbf{generalized Betz machine}. We discuss the general properties of generalized Betz machines in the next section.

At this point, we can understand why some conclusions derived from GPB often differ from real observations or more accurate numerical methods. Prescribing the wake static pressure is not driven by a physical mechanism; it is a condition that must be added when artificially constructing a Betz machine. Here, the total-pressure level $p_W^0$ cannot be lower than the upstream free-stream static pressure $p_\infty$, otherwise the total-pressure-conserving virtual wake cannot recover to $p_W$. This directly restricts $T \leq \frac{1}{2}\rho u_\infty^2 A$, artificially requiring
\begin{equation}
  C_T = \frac{T}{\frac{1}{2}\rho u_\infty^2 A}
      = \frac{p_\infty^0 A - p_W^0 A}{\frac{1}{2}\rho u_\infty^2 A} \leq 1.
  \label{eq:gpb-ct}
\end{equation}
Under real conditions, i.e., in the so-called ``turbulent wake state'', $C_T$ clearly exceeds 1. This is not, as some engineers believe, because reverse flow actually occurs and GPB cannot explain it; rather, it is because a real turbine is not a Betz machine and need not obey artificially imposed virtual assumptions. More precisely, this only shows that \textbf{a Betz machine with a thrust coefficient greater than 1 cannot be constructed}.

Similarly, the requirement of GPB and the Betz machine that $u_a$ cannot be less than $0.5u_\infty$, i.e., $k_{12}\geq 0.5$ or $a\leq 0.5$, is not a constraint reflecting an objective physical law. From fluid physics, the range of $u_a$ is not affected or restricted by $u_W$ at all, and \textbf{GPB itself cannot describe, let alone predict, flow reversal}. The reason a Betz machine requires a lower bound on $u_a$ is that for smaller $u_a$ no non-negative $u_W$ can be found such that the corresponding control volume satisfies global pressure balance. As shown in Appendix~B, when $u_a$ falls below a certain level, even the maximum magnitude of the downstream boundary resultant force $\widetilde{F}_{p,2}$ is smaller than the upstream boundary resultant force $\widetilde{F}_{p,1}$; in that case, no such actively pressure-balancing Betz machine can be constructed. Once again, a real turbine does not require global pressure balance of the control volume; this restriction on $u_a$ is likewise artificial rather than physical, and merely shows that \textbf{when $u_a<0.5u_\infty$, a Betz machine cannot be constructed}.

Recognizing that GPB is not actually a general method capable of describing all turbines, one realizes that combining it with other theoretical methods that rely more on real turbine data inevitably produces internal inconsistency in the integrated method. A typical practical example of this internal conflict is BEM. Mainstream design software implements BEM by combining GPB momentum theory with blade element theory; it directly uses airfoil lift and drag coefficients to calculate the blade-element forces, while also using the $C_T$--$a$ relation from GPB to establish the relation between $u_a$ and $T$ again. This coupling actually makes the BEM equation system overdetermined. From the perspective of physical conservation, the two equations describe the same physical object in different ways and in general do not hold simultaneously. From the methodological perspective, this coupling amounts to requiring a real turbine whose aerodynamic forces come from blade airfoils to also be a Betz machine satisfying the global pressure balance assumption, which in all likelihood makes the system inherently unsolvable. The author suspects that this is precisely why the mathematically simple BEM system (a nonlinear algebraic system) frequently fails to converge in practice: the system itself has poor mathematical properties.

On the other hand, early engineers who used BEM to design wind turbines may have noticed, to varying degrees, the inconsistencies between GPB and BEM, such as the wake treatment discussed above. To retain some GPB-derived results, such as the $C_T$--$a$ expression, without obvious conflict, they consciously ignored the wake representation of GPB when formulating and using BEM, essentially not using $p_W$ or $u_W$ and instead directly using conclusions expressed in terms of the induction factor. This is because, although GPB requires the flow to satisfy $a<0.5$, the expression $C_T=4a(1-a)$ can still be used to calculate thrust for real flows at $a\geq 0.5$ (of course, the control volume then necessarily has an unbalanced boundary pressure; this is a real flow that SCP can describe but GPB cannot). In this case, some expressions derived from GPB are still usable. In practice, of course, the thrust-coefficient expression is found not to match real turbine behavior; one can then apply quadratic-fit corrections based on experimental data (the author has not yet found a necessity for the quadratic form and suspects that this choice is mainly intended to connect smoothly, with continuous first derivative, to the quadratic expression in the GPB results). However, such treatment does not change the overdetermined nature of the equation system.

The existence of the overdetermined problem makes the BEM system theoretically unsolvable. Even if a result is obtained under some coincidental operating conditions or by relaxing the convergence tolerance, the three conservation laws cannot all be satisfied simultaneously in the BEM result, so conservation is violated. This differs from the actuator line method (ALM), which also uses blade element theory. In ALM, the blade-element aerodynamic force formula ultimately enters the CFD calculation as a source-term body force, and the equations actually solved simultaneously are the Navier--Stokes equations. This creates a natural gap between BEM and ALM when designing or verifying wind turbines. It is difficult for researchers to distinguish which ALM-CFD results can be used to improve BEM, or which BEM parameters are accurate enough to serve as ALM-CFD input. If results or intermediate parameters from the two approaches are mixed, as noted above, the causes of discrepancies and the defects of the assumptions are further concealed. This further demonstrates the importance of the general SCP established in this paper: as an integral-equation formulation, it strictly preserves the conservation properties that are most essential to the Navier--Stokes equations. The current nonlinear system of SCP leaves one free variable, which allows it to be combined with more complete partial-differential governing equations (in effect, leaving room for the pressure Poisson equation) and to use more accurate experiments or simulations to provide closure for the new assumptions, rather than forcibly imposing an unreasonable assumption that conflicts with measured or simulated data. In other words, SCP is naturally a systematic integrative architecture for wind energy aerodynamics that can incorporate multiple research methods.

To summarize, the analysis shows that GPB is not a universal method capable of explaining all turbines; it actually describes a Betz machine that actively controls global pressure balance, and its conclusions apply only to this special virtual turbine. Forcibly applying GPB conclusions to the design or verification of real turbines inevitably leads to momentum non-conservation in the flow field. The SCP proposed in this paper is a more reasonable general framework with two features: (1) strict consistency with conservation laws; and (2) compatibility with other numerical solutions of partial differential equations and with measurement/test data.

\section{Characteristics of Lateral Pressure Compensation}

Regarding the establishment of SCP, a potential challenge from engineering rather than mathematics is: GPB has been used in modern wind energy for nearly half a century; why have many engineers not noticed this problem in long-term practice? Is it because the magnitude of the so-called pressure compensation $F_p$ is much smaller than the thrust level of interest and can be neglected in engineering? This section addresses this question.

Based on the preceding sections, we find that describing the thrust behavior of a real wind turbine in a flow does not actually require considering stage 3, the downstream region. For stages 1 and 2 together,
\begin{equation}
  \rho u_a A (u_a - u_\infty) = -T + p_\infty A_\infty + F_{p,1} - p_H A.
  \label{eq:upstream-combined}
\end{equation}
To ensure generality for wind turbines with different thrust characteristics, we focus on the resultant upstream boundary force $\widetilde{F}_{p,1}$ on the right-hand side and its magnitude relative to the momentum change across the two stages. We define the relative error of conservation violation introduced by GPB as
\begin{equation}
  \frac{\widetilde{F}_{p,1}}{\rho u_a A (u_\infty - u_a)}
    = \frac{(1-k_{12})^2 + \dfrac{p_\infty}{\frac{1}{2}\rho u_\infty^2}}
           {2k_{12}(1-k_{12})}.
  \label{eq:error-tilde}
\end{equation}
According to Appendix~C, in incompressible flow the dynamic pressure is usually much smaller than the static pressure, so the dimensionless pressure term in the numerator on the right-hand side is much greater than 1. For typical wind energy operating parameters, the relative error contributed by this term from the free stream alone exceeds 1000. The resultant upstream boundary force is therefore by no means negligible relative to the momentum change and thrust; on the contrary, the latter is smaller than the former in order of magnitude. If we consider that $p_H$ cancels the pressure contribution of the free-stream boundary in the upstream resultant force, then, focusing only on the upstream lateral pressure compensation $F_{p,1}$, the corresponding relative error indicator can be defined as
\begin{equation}
  \Delta = \frac{F_{p,1}}{\rho u_a A (u_\infty - u_a)}
         = \frac{1-k_{12}}{2k_{12}}.
  \label{eq:delta}
\end{equation}

We find that $\Delta$ is directly related to $k_{12}$ and increases as $u_a$ decreases. At $a=0.25$, $\Delta$ is about 16.67\%, and when $a$ increases to $0.5$, this ratio rises to 50\%. At high induction factors, this relative error can even exceed 100\%. This means that even the lateral pressure compensation alone is far from negligible; it strongly affects the calculated thrust.

\begin{figure}[htbp]
  \centering
  \includegraphics[width=0.6\textwidth]{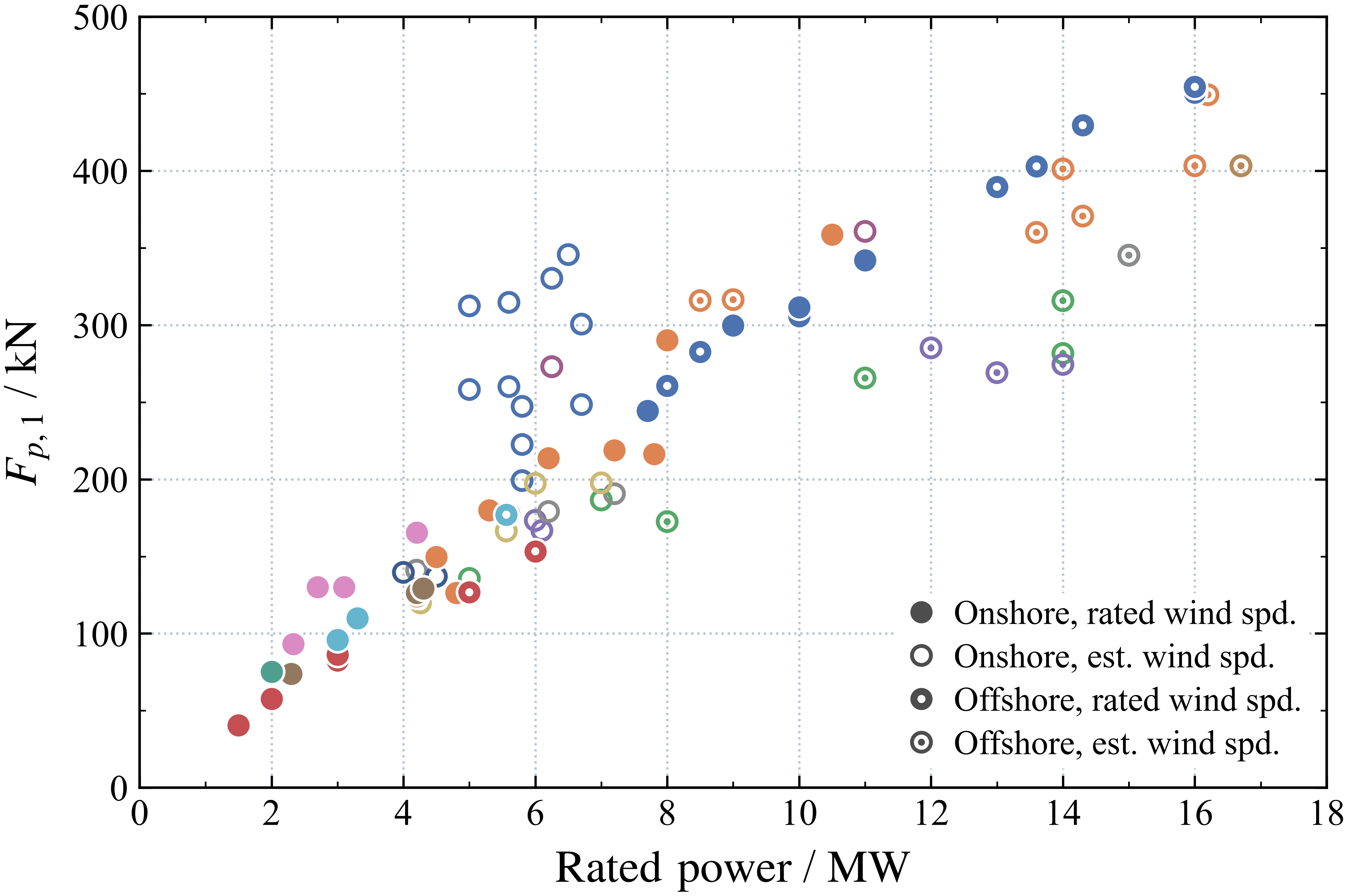}
  \caption{Upstream lateral pressure compensation for wind turbines of different power ratings.}
  \label{fig:pressure-compensation}
\end{figure}

Note that the above relative deviation is only a dimensionless ratio and does not reflect the actual magnitude of the force. As the rated power of wind turbines increases, the absolute magnitude of the compensation force also increases. Figure~\ref{fig:pressure-compensation} shows the absolute levels of $F_{p,1}$ for 14 turbine manufacturers. The turbine models were selected to cover as wide a range of power ratings as possible. The scattered points were calculated from rated power, rated wind speed, and swept area provided by manufacturers or reliable third-party certification; solid markers are used where a definite rated wind speed is available, while open circles use wind speeds estimated from turbines of the same class. To avoid potential controversy, the names of the manufacturers are omitted and only colors are used for distinction.

From the figure, as turbine size and power rating increase, the level of lateral compensation pressure corresponding to the momentum method also increases, roughly proportionally. In fact, if all factors are idealized and a turbine is assumed to reach rated power at the GPB peak power coefficient, $F_{p,1}$ would follow an ideal straight line against rated power; lower power coefficient and lower rated wind speed both increase the slope of this line. The figure shows that the absolute magnitude of the upstream pressure compensation relative to the momentum change is not only non-negligible but also causes a very substantial error in thrust calculation (momentum-conservation violation), and the absolute level of this error grows as turbines become larger.

A widely recognized consensus concerning upsizing is that dimensional scaling cannot keep all dimensionless numbers the same. Unlike abstract theoretical derivations, in modern wind turbine manufacturing, composite blades do not gain a proportional increase in absolute load-carrying capacity with increasing size; rather, they face greater challenges \citep{Veers2019}. This means that conservation violation has a greater impact on the design of large turbines. As aerodynamic loads increase, the absolute thrust deviation caused by neglecting pressure compensation grows, with greater consequences for the reliability of structural and strength designs based on GPB results. Because $F_{p,1}$ is usually non-negative, safety-margin design using GPB is very likely to provide insufficient design margin, creating greater safety risks for higher-power turbines.

Similarly, although the downstream lateral compensation force $F_{p,2}$ can be decoupled from thrust in SCP, it remains crucial in the conservation violation caused by GPB. From the preceding analysis of SCP, real flows have no physical lower bound on $u_a$, and the theoretical equations are self-consistent and complete. For any given $u_a$ and corresponding $T$, the corresponding $p_W^0$ can be obtained. In this case,
\begin{equation}
  \frac{p_W^0}{\frac{1}{2}\rho u_\infty^2}
    = \frac{p_\infty^0}{\frac{1}{2}\rho u_\infty^2} - C_T.
  \label{eq:pw0-ratio}
\end{equation}
Then, the state of stage 3 in the downstream region only needs to maintain the total-pressure-conserving velocity recovery process according to $p_W^0$. Therefore, we define the following dimensionless indicator for $F_{p,2}$:
\begin{equation}
  C_{F_{p,2}}
    = \frac{F_{p,2}}{\frac{1}{2}\rho u_\infty^2 A}
    = \frac{1-k_{23}}{k_{23}}
      \left[
        \frac{p_\infty^0}{\frac{1}{2}\rho u_\infty^2} - C_T - k_{12}^2 k_{23}
      \right].
  \label{eq:cfp2}
\end{equation}

\begin{figure}[htbp]
  \centering
  \includegraphics[width=0.6\textwidth]{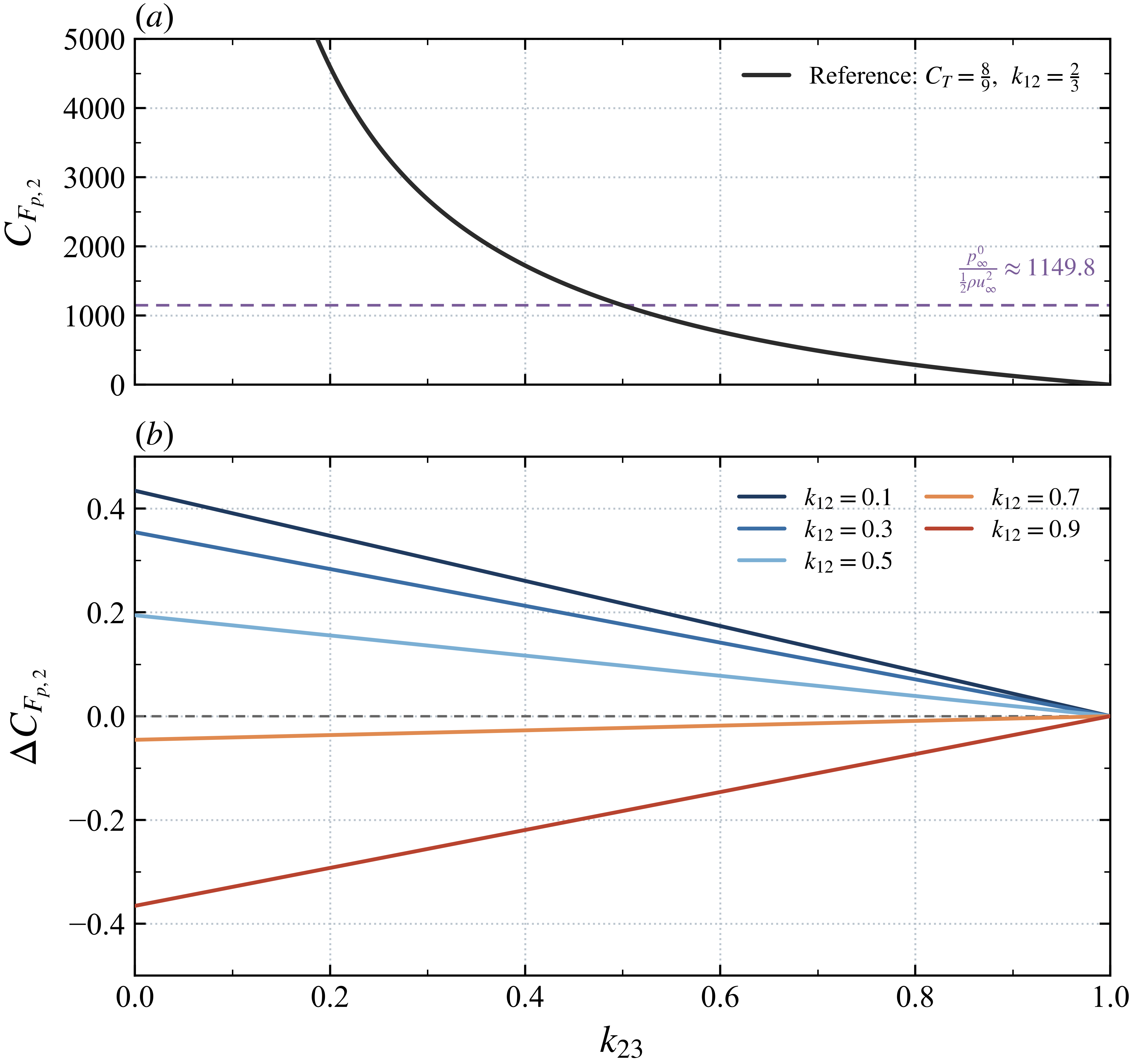}
  \caption{Variation of the downstream lateral pressure compensation coefficient with the degree of wake development under different values of $k_{12}$. (\textit{a}) Reference curve; (\textit{b}) differences from the reference curve.}
  \label{fig:cfp2-k12}
\end{figure}

Figure~\ref{fig:cfp2-k12} shows the trend of the downstream compensation force coefficient with $k_{23}$ (the degree of wake development) under different values of $k_{12}$. The upstream parameters are taken at a standard atmospheric pressure and a wind speed of $12\ \mathrm{m/s}$, representing a typical operating condition. Since the curves for different parameters are very close, the upper panel shows the trend of the baseline curve, while the lower panel shows only the difference between each curve and the baseline. The figure shows that the first term in square brackets on the right-hand side of Eq.~\eqref{eq:cfp2} already contributes a magnitude much greater than 1, which means that the downstream pressure compensation alone cannot be neglected in magnitude. Compared with the first term determined by free-stream parameters, the relative change in the compensation force caused by varying $k_{12}$ is small (at most on the order of unity), whereas the truly influential parameter is $k_{23}$, associated with the velocity variation in stage 3: as $k_{23}$ decreases, $C_{F_{p,2}}$ increases rapidly.

\begin{figure}[htbp]
  \centering
  \includegraphics[width=0.6\textwidth]{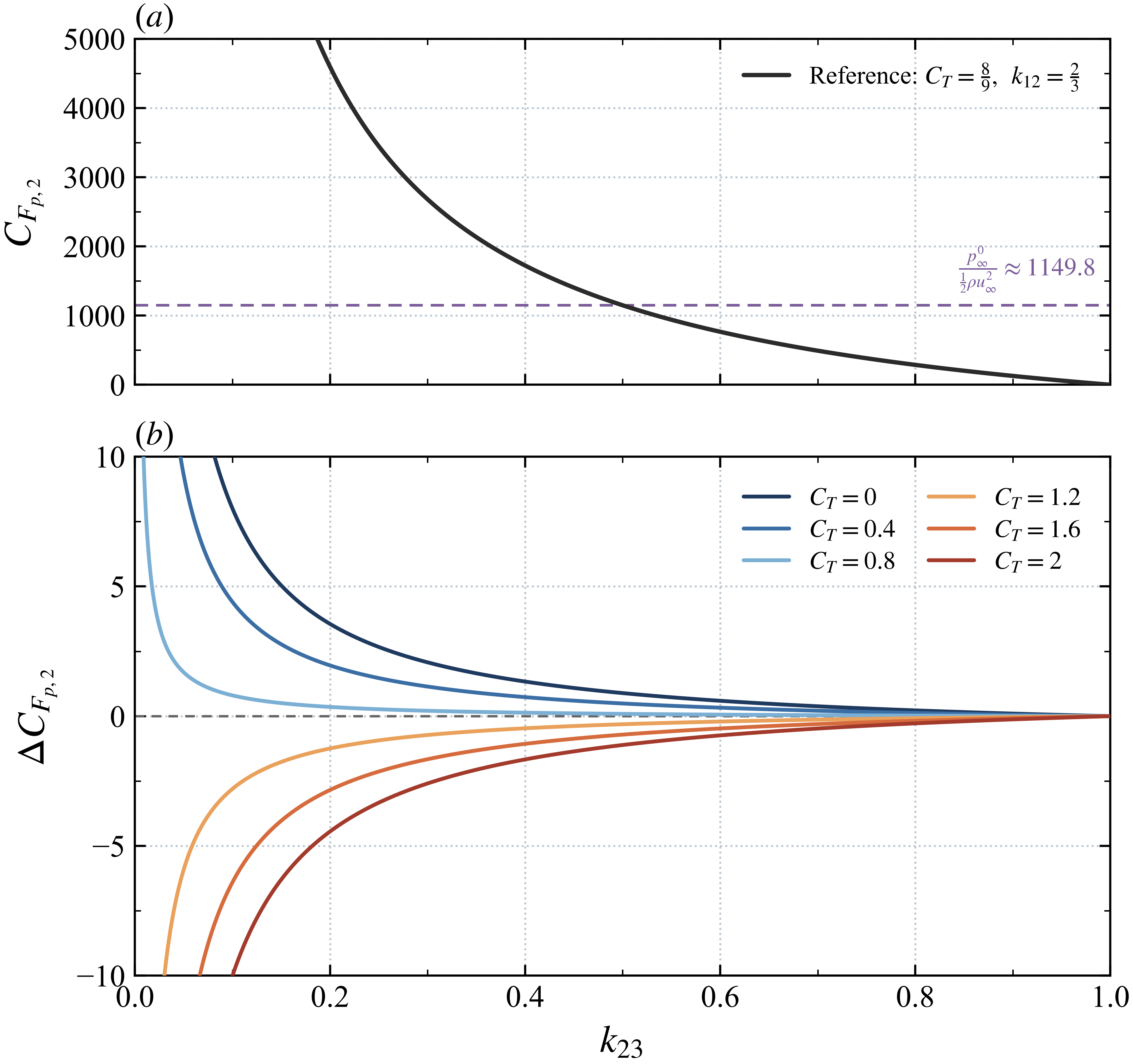}
  \caption{Effect of the thrust coefficient on the variation of the downstream lateral pressure compensation coefficient with the degree of wake development. (\textit{a}) Reference curve; (\textit{b}) differences from the reference curve.}
  \label{fig:cfp2-ct}
\end{figure}

Similarly, Figure~\ref{fig:cfp2-ct} shows the effect of the thrust coefficient on the variation of the downstream compensation force coefficient with the degree of wake development. As $C_T$ increases, the downstream lateral compensation force at the same $k_{23}$ decreases; this difference grows as $k_{23}$ decreases and exhibits a clear nonlinear rapid increase as $k_{23}$ approaches zero. Overall, $C_T$ has a stronger effect on the compensation coefficient than $k_{12}$, but still a markedly weaker effect than $k_{23}$. In summary, $F_{p,2}$ is likewise non-negligible relative to the flow. Among the parameters affecting its magnitude, the free-stream parameters and $k_{23}$ have the greatest influence, followed by $C_T$, while $k_{12}$ has the least influence.

\section{Validity of the Betz Limit}

This section further examines the validity of the Betz limit and extends the central idea of GPB to introduce generalized Betz machines, which can achieve theoretical maximum efficiencies higher than the Betz limit without violating the GPB global pressure balance assumption, again showing that the limit $0.593$ is not physical.

As noted above, the conventional momentum theory GPB carefully constructs a pressure-balance-oriented thrust-producing turbine whose power coefficient depends only on $k_{12}$ and has a theoretical upper limit of exactly $16/27$. It cannot operate for $k_{12}<0.5$, not because the downstream flow would physically exhibit reverse flow, but because the internal computational procedure used for active control is defective and cannot calculate a thrust satisfying global pressure balance. In addition to global pressure balance, this turbine also relies on the extra assumption $p_W=p_\infty$; we call it a strict-sense Betz machine. If a Betz machine operates in a real flow, it actually relies on a virtual total-pressure-conserving wake rather than a real wake: the wake corresponding to $u_W$ and $p_W$ need not exist physically; it only needs to satisfy the total-pressure conservation relation so that the thrust can be calculated. Therefore, the Betz machine does not care about the specific spatial coordinates or wake length corresponding to these two parameters, or whether the wake contains more complex reverse flow and mixing; \textbf{none of these affect the thrust it provides}.

\begin{figure}[htbp]
  \centering
  \includegraphics[width=0.6\textwidth]{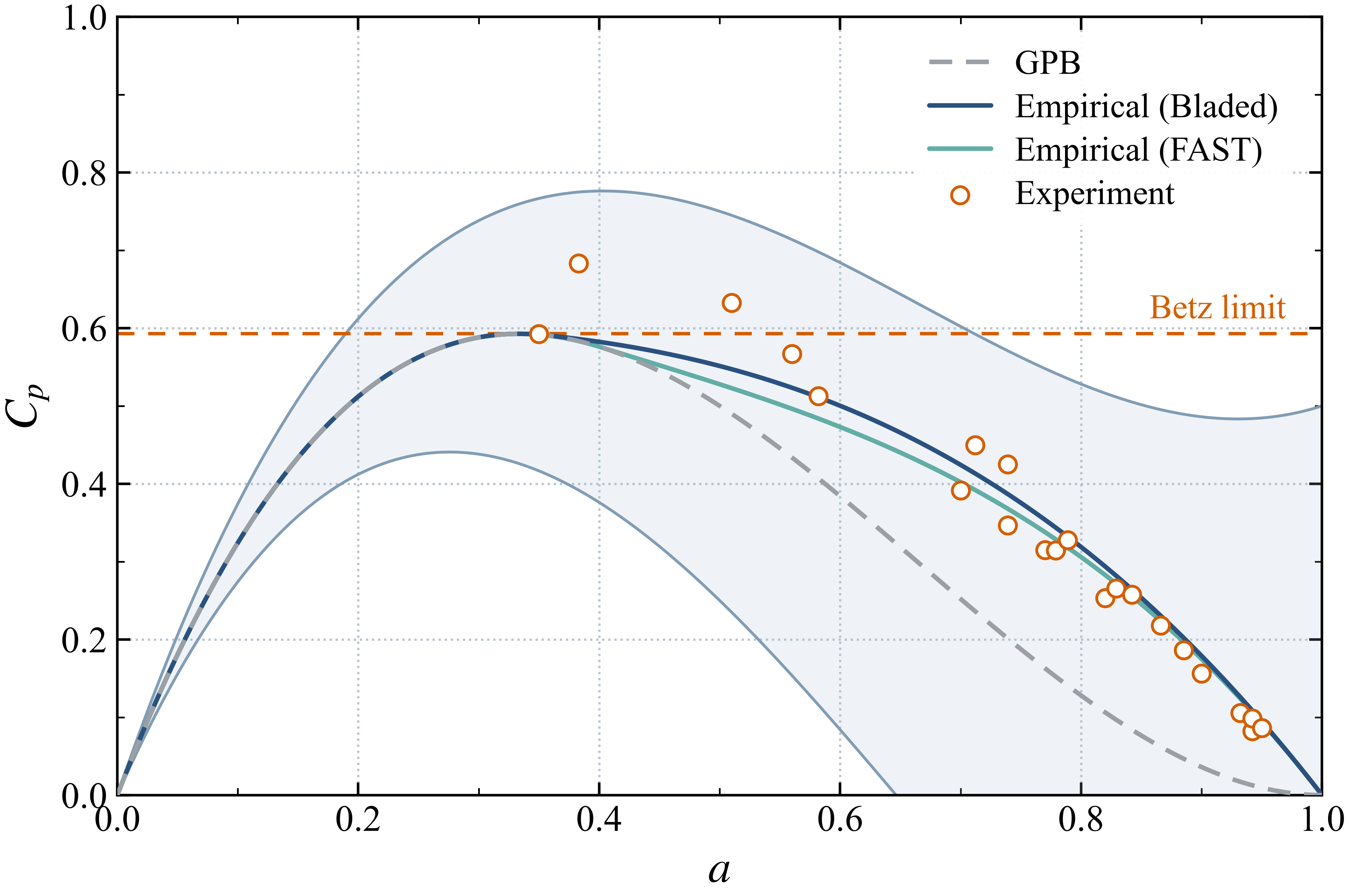}
  \caption{Power coefficient curves derived from mainstream GPB theory and the estimated error range.}
  \label{fig:gpb-error}
\end{figure}

Figure~\ref{fig:gpb-error} shows several classical power coefficient curves under the GPB framework. The experimental data points are taken from a figure in the monograph by \citet{Jenkins2021}; the solid lines represent empirical correction formulas (quadratic fits) for different high-induction-factor corrections commonly used in mainstream design software. The dashed line is the theoretical curve of the strict-sense Betz machine in GPB, and the possible error range of $C_p$ is estimated from the momentum-change level using the relative deviation $\Delta$ defined in the previous section. Note that some existing experimental data points lie above the Betz limit.

An interesting phenomenon is that the experimental data points and the multiple empirical curves fitted to them all fall within the error range of the theoretical dashed curve. The error range in the figure is calculated as $\pm\Delta(1-a)$, accounting for both positive and negative deviations. However, as discussed above, $F_{p,1}$ is usually non-negative, so the deviation should be positive, consistent with the fact that the scatter points and empirical curves in the figure all lie in the upper half. Therefore, a large part of the power deviation observed in practice may originate from neglecting the lateral pressure compensation (conservation violation). This means that, from an engineering perspective, the constraint imposed by the Betz limit is not as strong as the industry has assumed, in agreement with the conclusions reached above.

Here we emphasize that the above error range is an estimate based on the order of magnitude of the pressure compensation, not a fully determined error value, because the actual momentum change of the flow required in the calculation varies with the operating condition and the specific thrust, and has no single fixed value. The range is intended mainly to illustrate the possible magnitude of the error; the true upper bound for a real flow may well be higher or lower. It is therefore not difficult to understand why the $C_p$ range does not shrink to zero as $a$ approaches 1: the $k_{12}$ in the denominator of $\Delta$ is canceled by the velocity multiplier.

\subsection{Generalized Betz Machines}

A generalized Betz machine is a virtual turbine that requires complete pressure balance at the control-volume boundary but does not require the virtual wake pressure to recover to the free-stream pressure. With respect to global pressure balance and Eq.~\eqref{eq:global-pressure-balance}, the generalized Betz machine is completely identical to the strict-sense Betz machine obtained from GPB. Unlike the strict-sense Betz machine, the generalized Betz machine can achieve pressure balance without forcing $p_W=p_\infty$; the virtual wake pressure may differ from the free-stream pressure (usually being lower).

\begin{figure}[htbp]
  \centering
  \begin{minipage}[t]{0.3\textwidth}
    \centering
    \includegraphics[width=\textwidth]{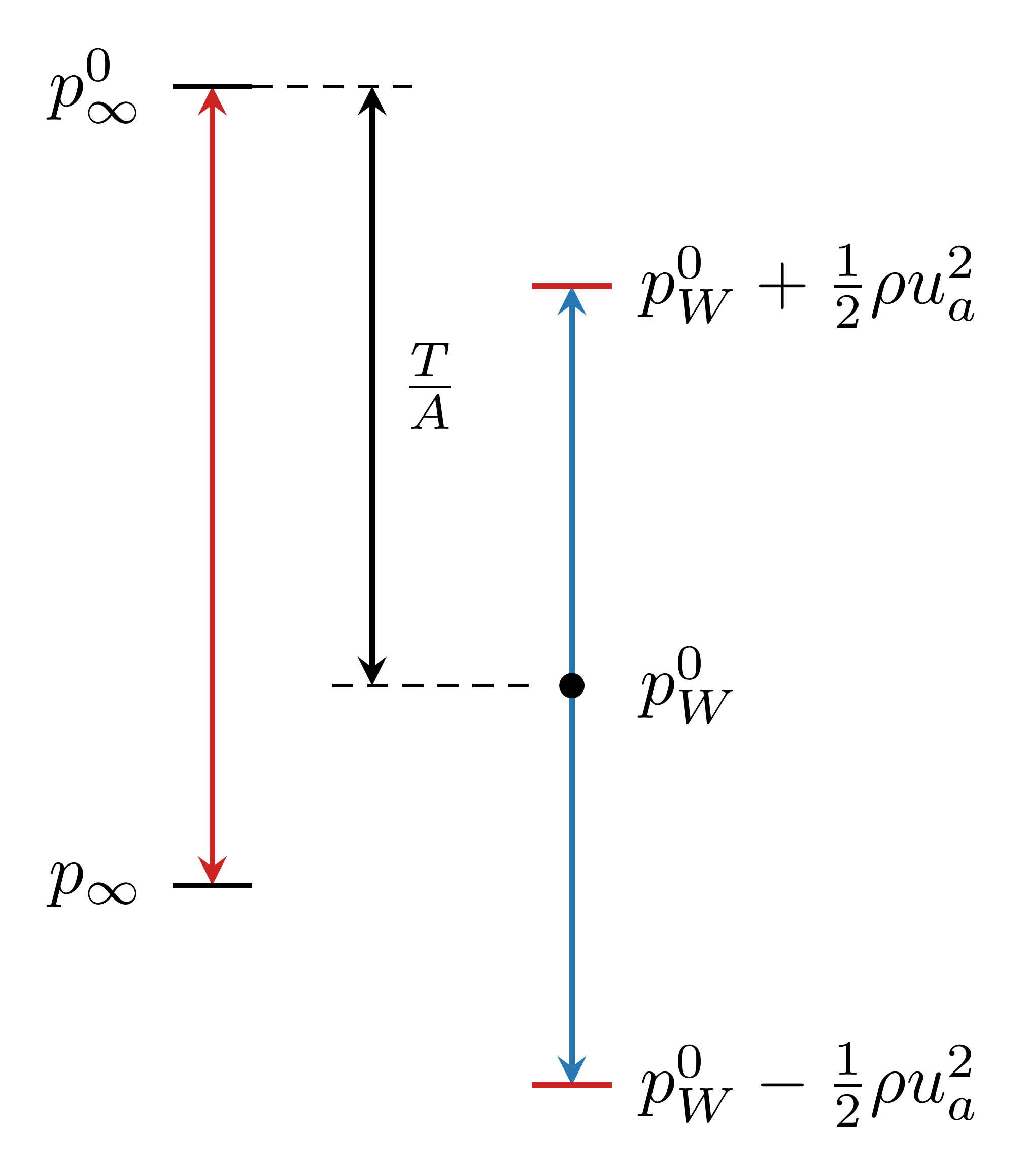}\\
    (\textit{a})
  \end{minipage}\hspace{0.1\textwidth}
  \begin{minipage}[t]{0.3\textwidth}
    \centering
    \includegraphics[width=\textwidth]{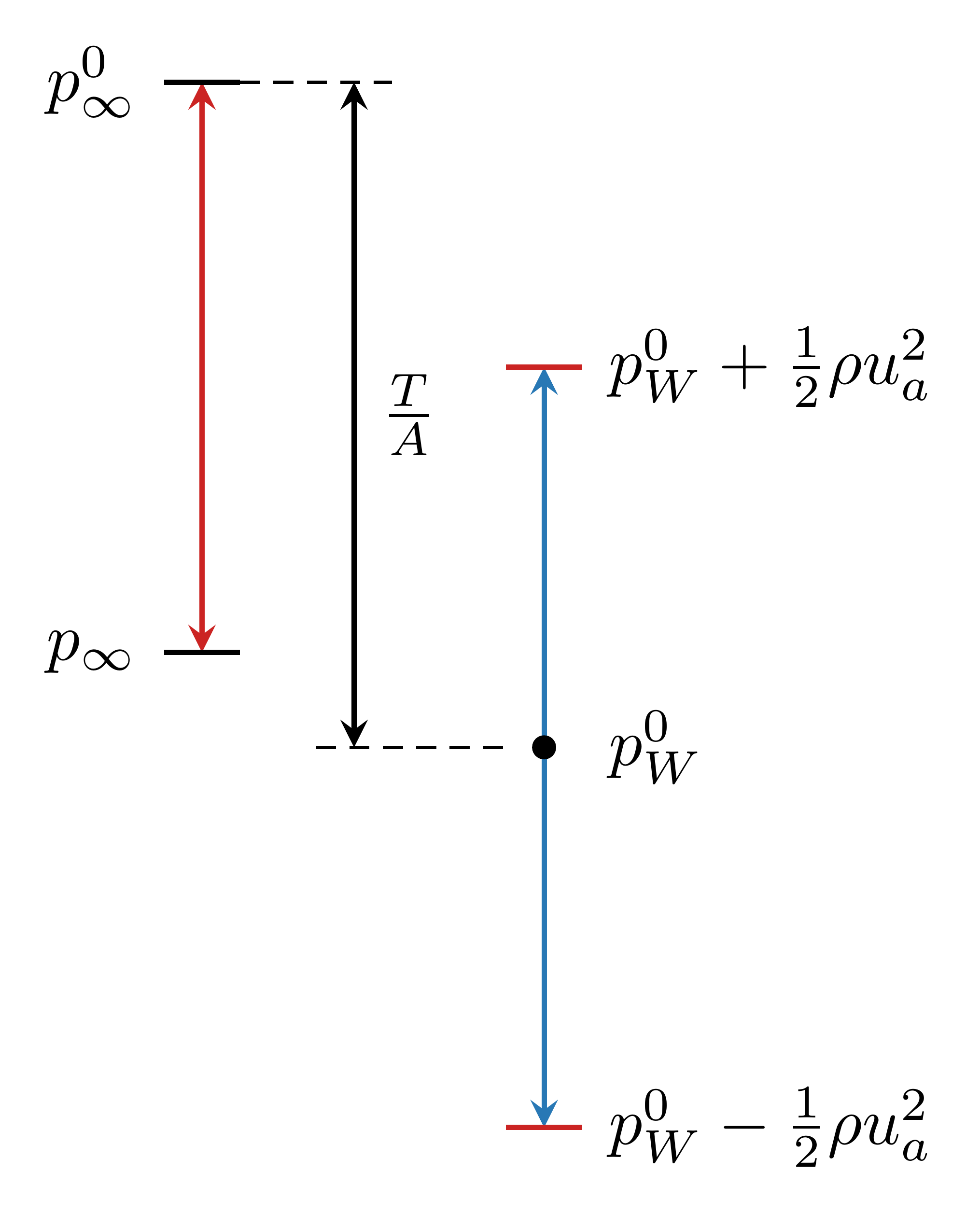}\\
    (\textit{b})
  \end{minipage}
  \caption{Relative magnitudes of the resultant pressure forces on the upstream and downstream outer boundaries of the control volume. (\textit{a}) Lower thrust level; (\textit{b}) higher thrust level.}
  \label{fig:pressure-balance}
\end{figure}

According to Appendix~B, the resultant boundary forces upstream and downstream are
\begin{align}
  \widetilde{F}_{p,1} &= p_\infty A + \frac{1}{2}\rho u_\infty^2 (1-k_{12})^2 A, \label{eq:Ftilde1-balance}\\
  \widetilde{F}_{p,2} &= -\left[p_W^0 A + \frac{1}{2}\rho u_a^2 (1-2k_{23}) A\right]. \label{eq:Ftilde2-balance}
\end{align}
Here, the upstream resultant force is always positive, and the downstream resultant force is always negative. To compare their magnitudes and determine when pressure balance is possible, Figure~\ref{fig:pressure-balance} shows the relative magnitudes of the resultant forces, with the left panel corresponding to a lower thrust level and the right panel to a higher thrust level. Different colors indicate the ranges of the upstream and downstream resultant forces, whose specific values are determined by $k_{12}$ and $k_{23}$, respectively; the lower and upper bounds of the downstream resultant force are determined by $k_{12}$.

For a flow with fully specified inflow conditions, at any given $u_a$, achieving complete pressure balance at the upstream and downstream control-volume boundaries requires adjusting the downstream resultant pressure force to cancel the always-positive upstream resultant pressure force. The downstream resultant force then has two independent variables, $p_W^0$ and $k_{23}$; that is, for any specified thrust, the size of the downstream control volume must be adjusted to find a matching $k_{23}$ that achieves global pressure balance, and vice versa.

When the upstream resultant force $\widetilde{F}_{p,1}$ is determined, the half-width of the downstream resultant force centered at $p_W^0$ is determined; $k_{23}$ determines whether a $-F_{p,2}$ equal to $\widetilde{F}_{p,1}$ can be found within this range. Note that if
\begin{equation}
  p_W^0 + \frac{1}{2}\rho u_a^2
    \leq p_W^0 + \frac{1}{2}\rho u_\infty^2 < p_\infty,
  \label{eq:balance-condition}
\end{equation}
then for any $k_{12}$, no $k_{23}$ exists such that the thrust $T$ can achieve global pressure balance of the control volume. Correspondingly,
\begin{equation}
  C_T = \frac{p_\infty^0 - p_W^0}{\frac{1}{2}\rho u_\infty^2} > 2.
  \label{eq:ct-gt2}
\end{equation}
That is, \textbf{a generalized Betz machine cannot produce a thrust coefficient greater than 2}. When the thrust coefficient exceeds 2, global pressure balance can never be achieved, and no generalized Betz machine can be constructed. Thus, as long as the global pressure balance restriction exists, the generalized Betz machine still has an upper bound on the thrust coefficient and cannot produce larger thrust, artificially limiting the output power. The difference is that the $C_T$ of a generalized Betz machine can now exceed 1 (see Appendix~B for more detailed bounds related to $k_{12}$). This is precisely the result of the generalized Betz machine not being subject to the second GPB restriction on $p_W$; it now has the potential to deliver higher power.

For a generalized Betz machine, rearranging the global pressure balance equation yields
\begin{equation}
  \frac{p_\infty - p_W}{\frac{1}{2}\rho u_\infty^2} + (1-k_{12})^2
    = k_{12}^2 (1-k_{23})^2.
  \label{eq:general-balance}
\end{equation}
Define the virtual pressure loss coefficient of the downstream control volume as
\begin{equation}
  b_W \equiv \frac{p_\infty - p_W}{\frac{1}{2}\rho u_\infty^2}.
  \label{eq:bw-def}
\end{equation}
Substituting into the balance expression gives
\begin{equation}
  k_{13} = k_{12} - \sqrt{b_W + (1-k_{12})^2}.
  \label{eq:k13-solution}
\end{equation}
It is clear that when $b_W=0$, the above expression reduces to $k_{13}=2k_{12}-1$, which is the wake-velocity relation of the strict-sense Betz machine. Thus, the strict-sense Betz machine is a special case of the generalized Betz machine at $b_W=0$. Since $k_{13}$ must be non-negative, $k_{12}$ must be further restricted:
\begin{equation}
  k_{12} \geq \frac{b_W+1}{2}.
  \label{eq:k12-bound}
\end{equation}
Similarly, when $b_W=0$, this reduces to the strict-sense Betz-machine restriction $a\leq 0.5$. Again, this restriction is not a physical constraint but a purely mathematical restriction under an artificial assumption; the generalized Betz machine is still a virtual turbine with actively imposed restrictions, only weaker than those of the strict-sense Betz machine specified by GPB. We can now calculate the thrust coefficient of the generalized Betz machine:
\begin{align}
  C_T &= \frac{T}{\frac{1}{2}\rho u_\infty^2 A}
       = \frac{\rho u_a A (u_\infty - u_W)}{\frac{1}{2}\rho u_\infty^2 A} \nonumber\\
      &= 2k_{12}(1-k_{13}) \nonumber\\
      &= 2k_{12}\left(1-k_{12}+\sqrt{b_W+(1-k_{12})^2}\right) \nonumber\\
      &= 2(1-a)\left(a+\sqrt{b_W+a^2}\right).
  \label{eq:ct-general}
\end{align}
For the power coefficient,
\begin{align}
  C_p &= \frac{T u_a}{\frac{1}{2}\rho u_\infty^3 A}
       = \frac{\rho u_a^2 A (u_\infty - u_W)}{\frac{1}{2}\rho u_\infty^3 A} \nonumber\\
      &= 2k_{12}^2(1-k_{13}) \nonumber\\
      &= 2k_{12}^2\left(1-k_{12}+\sqrt{b_W+(1-k_{12})^2}\right) \nonumber\\
      &= 2(1-a)^2\left(a+\sqrt{b_W+a^2}\right).
  \label{eq:cp-general}
\end{align}
The peak of the above expression is located at
\begin{equation}
  a|_{C_p=C_{p,\max}} = \frac{2\sqrt{1-3b_W}-1}{3},
  \label{eq:opt-a}
\end{equation}
and the corresponding peak power coefficient is
\begin{equation}
  C_{p,\max} = \frac{8}{27}\left[1+9b_W+(1-3b_W)^{3/2}\right].
  \label{eq:cpmax}
\end{equation}

\begin{figure}[htbp]
  \centering
  \includegraphics[width=0.6\textwidth]{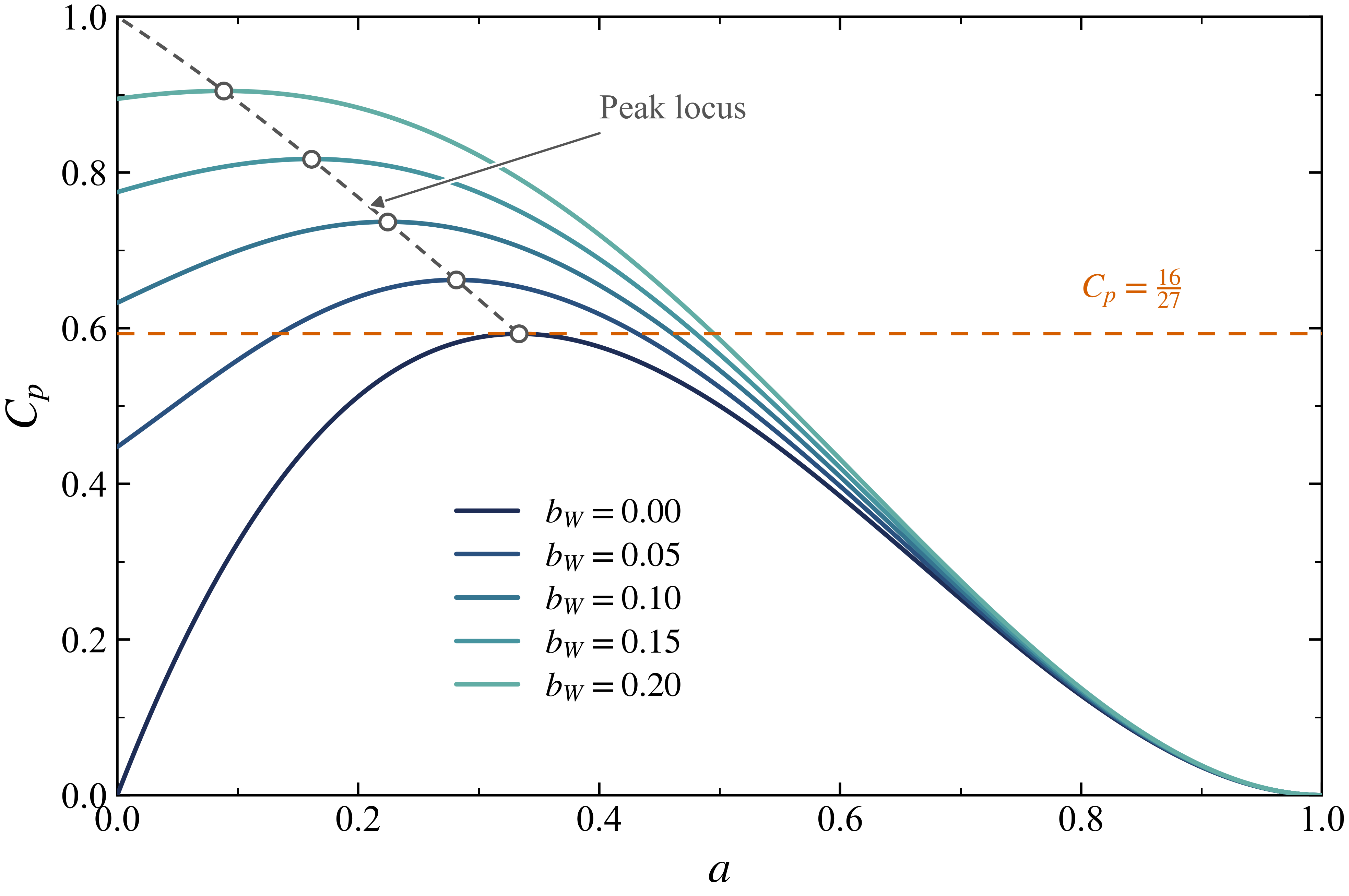}
  \caption{Power coefficient curves of generalized Betz machines for different values of $b_W$.}
  \label{fig:general-betz-cp}
\end{figure}

Figure~\ref{fig:general-betz-cp} plots power coefficient curves of generalized Betz machines for different values of $b_W$. As can be seen, as long as the virtual pressure loss coefficient is non-negative, the power of the generalized Betz machine is higher than that of the strict-sense Betz machine, and $16/27$ is no longer an insurmountable limit. When $b_W=0.1$, the power coefficient exceeds 0.6 for all $a$ up to 0.4. Moreover, the optimal axial induction factor of a generalized Betz machine is not $1/3$ either; it gradually shifts to the left as $b_W$ increases.

Mathematically, $b_W$ has two upper bounds: a hard upper bound, since by definition $b_W$ must be less than $1/3$, otherwise the argument of the square root becomes negative; and a soft upper bound of $1/4$, because when $b_W>1/4$ the peak induction factor becomes negative, $C_p$ decreases monotonically over the positive-$a$ range, and the peak can even exceed 1. When $b_W=1/4$, the peak power coefficient is exactly 1 at $a=0$. Why can the power coefficient exceed 1? Because in this case not only is all the kinetic energy utilized, but a portion of the pressure energy is also converted into mechanical energy output by the rotor. We do not discuss this further here because, according to Appendix~C, before this situation occurs, the incompressible assumption is violated first; this paper does not discuss the effects of compressibility or the corresponding theoretical framework.

Examining these properties gives a clearer understanding of the effects of the global pressure balance assumption and the restriction on $p_W$ in GPB. First, attributing the deviation of GPB from real wind turbines to wake pressure loss is incorrect. According to that explanation, generalized Betz machines would exhibit incomprehensible behavior: as $b_W$ increases, the turbine could output greater thrust and provide more energy. This is because $b_W$ represents only a pressure reduction, not a true pressure loss. In fluid mechanics, irreversible loss can occur only when the total pressure decreases; what occurs in the virtual wake of a generalized Betz machine is merely a total-pressure-conserving conversion between kinetic and pressure energy. On the other hand, precisely because the global pressure balance assumption is a fictitious restriction, the upper bound on energy output is set by it; once this artificial restriction is weakened (through the choice of $p_W$), the virtual turbine can naturally output higher thrust. The so-called wake pressure $p_W$ is entirely a virtual wake pressure, unrelated to a real wake, and it does not matter whether an actual wake can recover to the specified level; \textbf{only mathematical solvability is required}.

Thus, we have found and rigorously proved that \textbf{the Betz limit is merely the theoretical limit of a particular virtual turbine---the strict-sense Betz machine. It results from an artificial assumption and does not apply to all real turbines. By varying the strength of this artificial restriction, we have constructed a virtual turbine that exceeds the Betz limit---the generalized Betz machine. The conclusions for generalized Betz machines likewise do not apply to all real turbines}.

\section{Further Discussion on the Conservation-Preserving Momentum Method}

The foregoing sections provide a relatively complete derivation, proof, and analysis of the properties of the method. Building on this basis, this section attempts to explore more complex topics.

\subsection{Why the Fundamental Defect of GPB Has Not Attracted Attention}

Actually, according to the literature surveyed by the author, it is not that no researchers have noticed the lateral pressure compensation; however, the relevant studies stop at identifying its existence and do not derive or discuss its detailed properties. These studies therefore also fail to recognize the fundamental defect of GPB momentum theory, and some of their conclusions still directly follow the GPB treatment. As early as 1972, \citet{Goorjian1972} noticed that a term $X$ related to the static pressure on the lateral wall of the streamtube is missing from the momentum equation in GPB, but he did not discuss its effect. Building on this, \citet{Sorensen2011} further analyzed the effect of $X$ on $2u_a=u_\infty+u_W$; regrettably, although he included the contribution of $X$ to the thrust $T$ in the momentum equation, he still used the wake velocity of GPB momentum theory to treat the effect of lateral pressure compensation, and did not strictly include the contribution of lateral pressure compensation in the power coefficient calculation in addition to the fluid momentum change according to the momentum conservation equation.

Regarding why the limitations of the Betz limit have not been discovered in many years of wind energy engineering practice, the author has no definite conclusion at present, but offers several conjectures:

\begin{enumerate}
  \item The actual power coefficients of modern wind turbines are about 0.4--0.5, far below the theoretical limit of 0.593; whether the theoretical upper limit is 0.593 or 0.8 makes no difference to actual operation.
  \item The Betz limit strictly concerns aerodynamic efficiency, for which measured data are very scarce. The power curve reported for a real wind turbine actually corresponds to the combined efficiency of aerodynamic, mechanical, and electrical efficiencies; this introduces many confounding factors and makes it very difficult to determine the aerodynamic efficiency specifically.
  \item The design and control of most turbines use $a=1/3$ by default as the optimal operating point, which to some extent actively limits the achievable power range. The standardized operating strategies of modern large turbines are unlikely to actively deviate from a predetermined design point, as doing so may raise safety issues.
  \item Although CFD methods (mainly LES) are widely used in wind energy science to compute wind farm wakes, there are virtually no CFD cases that actually resolve the blade-wall mesh. This would entail prohibitively high costs for large-scale parallel computation; even RANS is extremely expensive, let alone LES. Consequently, almost all LES calculations, or simpler laminar calculations, simplified the turbine using actuator disk (ADM) or actuator line (ALM) models; the former directly uses GPB conclusions, while the latter, being based on airfoil data from a designed blade, is also subject to limitations similar to point 3.
  \item Even with ALM-LES, calculating only a single design operating case can hardly yield a power coefficient curve; the required data points cannot be represented by the single-digit number of operating conditions typical of current literature. Researchers have no incentive to spend such high time and computational costs solely to verify a seemingly uncontroversial foundational theory.
\end{enumerate}

In the author's view, the most likely reasons are the first and second.

\subsection{Which Existing Design and Analysis Methods Remain Reliable}

It is entirely clear that any method that simultaneously uses conclusions from GPB power coefficient expressions and blade-element airfoil data is mathematically overdetermined. This means that BEM methods in mainstream design software all suffer from momentum-conservation violation. This may not be obvious at low power ratings (at most convergence difficulties), but the deviation becomes increasingly significant for high-power turbines.

Methods that use only GPB momentum theory or ADM-CFD do not have an overdetermination problem, but it should be noted that the flow results and parameters then apply only to Betz machines and are not generalizable to all wind turbines. Here, ADM-CFD has some advantages over GPB: it can continue calculating the flow field and corresponding thrust at $a\geq 0.5$. Because ADM-CFD computes a more realistic wake, it does not necessarily maintain pressure balance in a real flow field (and it does not exhibit conservation violation); it can be viewed as a particular turbine with actively controlled thrust $C_T=4a(1-a)$ (the expression imposes no requirement on the virtual wake).

The ALM-CFD method is currently the most reliable at the mechanistic level. It directly uses airfoil data to calculate the real thrust, consistent with the core idea of SCP; it introduces no GPB pressure balance assumption and instead leaves closure of the nonlinear system to the Navier--Stokes equations. ALM-CFD does not conflict with the integrated framework established by SCP, does not cause momentum-conservation violation, and its results can be used in SCP analysis. The main problem with ALM-CFD is that smearing or smoothing of the volume force changes the flow field; compared with real flow, many flow features are distorted or erased, which in turn causes errors when SCP incorporates ALM-CFD conclusions or fitting results. However, the underlying cause of this problem is the complex nature of the pressure Poisson equation. At present, there is no better solution other than CFD calculations that directly resolve the blade airfoil geometry and mesh.

\subsection{Generalizability of the Conservation-Preserving Momentum Method}

This paper has repeatedly used the expression ``real flow'', which may invite controversy: the equations of SCP are derived for one-dimensional inviscid flow, which differs from three-dimensional viscous turbulent flow. Moreover, will the conclusions of SCP change when generalized to more complex practical flows? This section addresses these potential concerns.

First, the term ``real flow'' in this paper focuses on a flow different from the GPB assumption, namely one that strictly satisfies mass, momentum, and energy conservation---a basic property that a real flow must possess but GPB lacks. In this context, the flow described by SCP is closer to a real flow than the flow assumed by GPB. There is no controversy on this point in fluid mechanics or aerodynamics.

Second, the core of SCP consists of three points:
\begin{enumerate}
  \item lateral pressure compensation cannot be neglected to force pressure balance;
  \item thrust is physically determined only by the geometric configuration and local flow-field properties;
  \item apart from the total pressure in the downstream region, no other wake parameter imposes an additional restriction on thrust.
\end{enumerate}
These three points are exactly the same for three-dimensional viscous turbulent flow and one-dimensional inviscid flow.

In specific mathematical form, however, three-dimensional flow, molecular viscosity, and turbulence will cause some changes in the macroscopic expressions. These changes are even smaller than might be expected and are unlikely to overturn the qualitative conclusions of this paper. The following details how these factors, not considered in this paper, affect the specific formulas (or, equivalently, the directions for further development of the SCP general integration framework).

\begin{enumerate}
  \item In the momentum equations \eqref{eq:mom-stage1}--\eqref{eq:global-momentum}, $A$ can be replaced by an area element $\delta A$; for a control-volume element in three-dimensional inviscid flow, the streamwise momentum conservation equation is exactly the same. For viscous flow, however, an additional source term appears on the right-hand side, namely the viscous stress on the control-volume boundary determined jointly by molecular viscosity and the velocity-gradient tensor. Once this stress is included, the macroscopic boundary action contains both normal and shear stresses, and it is even less possible for the resultant force to be zero. The same applies to turbulent flow: if the equations are regarded as momentum conservation for the mean velocity field, one only needs to add the Reynolds stress to the molecular viscous stress. Although these two stresses affect the thrust, they do not affect the validity of SCP.
  \item Three-dimensional velocity, viscous flow, and turbulent flow all change the energy equations \eqref{eq:energy-up}--\eqref{eq:energy-down}; Bernoulli's law no longer holds. However, these changes can all be formally absorbed by $p_1+\frac{1}{2}\rho u_1^2=p_2+\frac{1}{2}\rho u_2^2+X$: $X$ includes the difference between azimuthal and radial kinetic energy, the total-pressure loss due to molecular viscous dissipation, and the total-pressure loss due to turbulent-fluctuation dissipation. Therefore, changes in the energy equations also do not alter the conclusions of this paper (only the expression for pressure compensation changes).
\end{enumerate}

In summary, the three core conservation properties and main conclusions of SCP will not change because of the above factors, and the core underlying conclusions are universal and generalizable. Of course, SCP is ultimately a simplified model positioned similarly to GPB; its goal is to provide a more reasonable and more compatible framework architecture. At present, establishing an integrative wind energy science across multiple disciplines is essential for addressing the major challenges of wind energy science \citep{Veers2019}, and is also an important path for transforming wind energy from an engineering application into an independent engineering science \citep{Tsien1954}. The systematic framework established by the conservation-preserving momentum method is precisely an attempt toward this goal: it corrects the conservation violation of GPB while retaining compatibility with more accurate methods (measurement data or high-fidelity simulations). When integrating with methods from other disciplines, its boundaries are clear: it is easy to determine which parts of the discrepancy between measured data and theoretical predictions are caused by inaccuracy of the fluid-mechanics model and which should be addressed by materials mechanics or meteorology.

\subsection{The Missing Final Governing Equation of the Conservation-Preserving Momentum Method}

Although the conservation-preserving momentum method corrects and clarifies many problems in GPB, one issue remains: the nonlinear system of SCP still has one free parameter. For a turbine of fixed configuration in a real wind field, with the free-stream velocity and pressure specified, it can operate at only one definite $u_a$. What, then, is the missing control condition in SCP compared with actual physics?

The answer is a partial differential equation---the pressure Poisson equation. Equations \eqref{eq:mom-stage1}--\eqref{eq:mom-stage3} are essentially integral equations similar to the Reynolds transport equation. They are compatible with the momentum differential equations in the Navier--Stokes equations, but they lose information: the mechanism by which body forces change the pressure field is missing. The governing equation for this mechanism is precisely the pressure Poisson equation for incompressible flow:
\begin{equation}
  \nabla\cdot\left(\frac{1}{\rho}\nabla p\right)
    = -\nabla\boldsymbol{u}:\nabla\boldsymbol{u}^{\mathrm{T}}
      + \nabla\cdot\boldsymbol{f}.
  \label{eq:pressure-poisson}
\end{equation}

If we select a region (which may be a large control volume or a single grid cell) and integrate the above equation, Gauss's theorem gives
\begin{equation}
  \sum_f \overline{\left(\frac{1}{\rho}\nabla p\right)}_f \cdot \boldsymbol{S}_f
    = -\sum_f \overline{\left(\boldsymbol{u}\cdot\nabla\boldsymbol{u}\right)}_f \cdot \boldsymbol{S}_f
      + \sum_f \overline{\boldsymbol{f}}_f \cdot \boldsymbol{S}_f.
  \label{eq:poisson-integral}
\end{equation}
Observing this integral equation, the external force $\boldsymbol{f}$ can affect the pressure-gradient field only if it is non-zero on the control-volume boundary faces. Only when the control volume is sufficiently small (e.g., a CFD grid cell) can the integral equation correctly reflect the influence of the body force on the pressure field. If the control volume is very large and the external force action (e.g., the aerodynamic force of an airfoil) occurs only in a local region inside the control volume, then the integral equation cannot capture the effect of the external force as a source term on the pressure field; the relevant mechanism is hidden in the boundary conditions of the gradient field, which likewise requires the differential equation to reveal. This is why the momentum integral equations of SCP lose information.

Having understood the significance of the pressure Poisson equation, we can better appreciate the underlying logic of various research methods. ALM-CFD can obtain a definite $u_a$ compared with SCP because, in addition to using blade elements to calculate aerodynamic force, it implicitly introduces the pressure Poisson equation through CFD: the aerodynamic force acts as a source term in the pressure Poisson equation and transmits disturbances to the far field, determining the near-field flow characteristics from the incoming pressure and velocity. The system is then well-posed, which is why ALM-CFD can be incorporated into the SCP framework: it provides the final governing mechanism represented by the pressure Poisson equation. At the same time, we find that the pressure balance assumption introduced by GPB is actually an alternative to the pressure Poisson equation and plays a similar closing role; however, this assumption is too simple to approximate the extremely complex pressure Poisson equation, leading to conservation violation and loss of general explanatory power for real flows. In fact, the pressure Poisson equation is precisely the most difficult part of simplified momentum-theory corrections. In the unified momentum model established by \citet{Liew2024}, the most complicated part is still the pressure relation; they even had to retain a function $p^{N\!L}$ without a definite form to preserve interpretability for more complex flows.

In the author's view, using CFD throughout the wind turbine design stage is unrealistic because the computational cost is too high. A suitable path is to fit an empirical relation using more accurate methods (high-fidelity turbulence simulation or field measurements) and add it to the SCP framework to achieve closure. This empirical correlation is essentially a model of the disturbance-transmission mechanism of the Poisson equation, ultimately creating a new constraint linking far-field parameters to thrust:
\begin{equation}
  F(p_\infty, u_\infty, p_G, T, \dots)=0.
  \label{eq:farfield-constraint}
\end{equation}

It must be noted that ALM-CFD is still not a perfect solution for modelling the pressure-transmission mechanism. Although CFD retains the pressure Poisson equation from the equation standpoint, ALM usually uses a three-dimensional Gaussian function or a similar method to smear the point force over a region to avoid numerical instability. This smoothing process has already changed the value of the body force on the faces, so the resulting pressure field is no longer the pressure field corresponding to the real blade airfoil. To illustrate this, Appendix~D uses a Gaussian thrust distribution to obtain a one-dimensional analytical solution of the simplified Poisson equation. The system is ultimately closed by solving for the boundary pressure gradient:
\begin{equation}
  F\!\left[p_G, p'_G, T(x)\right]=0.
  \label{eq:gaussian-closure}
\end{equation}

\begin{figure}[htbp]
  \centering
  \includegraphics[width=0.6\textwidth]{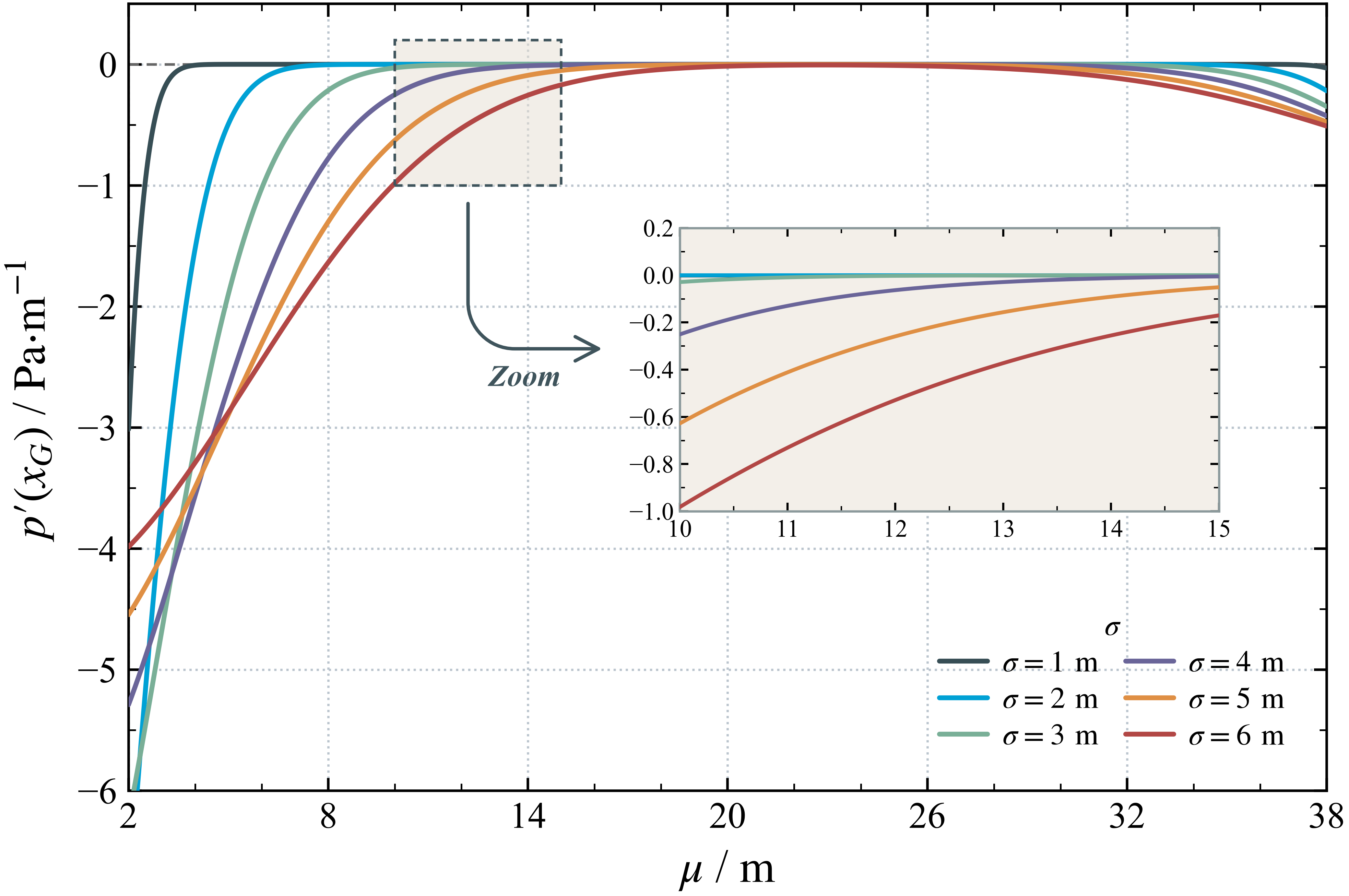}
  \caption{Pressure gradient at the upstream rotor location, $p'(x_G)$, obtained from Gaussian thrust distributions with different centers $\mu$ and widths $\sigma$.}
  \label{fig:dp-gauss}
\end{figure}

It is easy to see that the solution depends directly on $p'_G$, and the latter changes with the location of the thrust-distribution center and the distribution width even if the macroscopic thrust magnitude remains unchanged, as shown in Figure~\ref{fig:dp-gauss}. Moreover, in real flows the actual airfoil aerodynamic force distribution is far from being representable by certain specific distribution functions, so the resulting pressure distribution differences will be even larger and harder to predict.

\appendix

\section{Derivation of the Lateral Compensation Force}
\label{app:lateral}

\subsection{Lateral Pressure Compensation in the Upstream Region}

Both the upstream and downstream reversible deceleration stages of the rotor can be regarded as streamtubes with varying cross-sectional area. For the stage-1 upstream control volume, the continuity equation \eqref{eq:k12} and the energy equation \eqref{eq:energy-up} give
\begin{align}
  u_a &= k_{12}u_\infty, \label{eq:app-up-ua}\\
  p_G &= p_\infty + \frac{1}{2}\rho u_\infty^2\left(1-k_{12}^2\right). \label{eq:app-up-pG}
\end{align}
Substituting these two expressions into the momentum equation \eqref{eq:mom-stage1} gives the functional relation for the \textbf{stage-1 lateral compensation force}:
\begin{align}
  \frac{F_{p,1}}{A}
    &= p_\infty(1-k_{12}) + \frac{1}{2}\rho u_\infty^2(1-k_{12})^2 \nonumber\\
    &= (1-k_{12})\left[p_\infty + \frac{1}{2}\rho u_\infty^2(1-k_{12})\right].
  \label{eq:Fp1}
\end{align}
It follows that, apart from the free-stream parameters $p_\infty$ and $u_\infty$, $F_{p,1}$ depends only on $k_{12}$ (if the area $A$ is fixed).

\subsection{Lateral Pressure Compensation in the Downstream Region}

Similarly, for the downstream region, the stage-3 continuity equation \eqref{eq:k23} and momentum equation \eqref{eq:mom-stage3} give
\begin{align}
  u_W &= k_{23}u_a, \label{eq:app-down-uW}\\
  p_H &= p_W + \frac{1}{2}\rho u_a^2\left(k_{23}^2-1\right). \label{eq:app-down-pH}
\end{align}
Substituting these two expressions into the momentum equation \eqref{eq:mom-stage3} gives the relation for the \textbf{stage-3 lateral compensation force} expressed in terms of \textbf{downstream-region parameters}:
\begin{align}
  \frac{F_{p,2}}{A}
    &= p_W\frac{1-k_{23}}{k_{23}} - \frac{1}{2}\rho u_a^2(1-k_{23})^2 \nonumber\\
    &= \frac{1-k_{23}}{k_{23}}\left[p_W - \frac{1}{2}\rho u_a^2\left(k_{23}-k_{23}^2\right)\right].
  \label{eq:Fp2-first}
\end{align}
For later distinction, we call the above the \textbf{first downstream lateral compensation formula}, which involves only stage-3 parameters. If one wishes to relate the stage-3 lateral compensation force $F_{p,2}$ to the stage-1 free stream through $u_a=k_{12}u_\infty$, one obtains the \textbf{second downstream lateral compensation formula}, which contains no $u_a$:
\begin{equation}
  \frac{F_{p,2}}{A}
    = p_W\frac{1-k_{23}}{k_{23}}
      - \frac{1}{2}\rho u_\infty^2(k_{12}-k_{13})^2.
  \label{eq:Fp2-second}
\end{equation}

Note that the so-called wake pressure $p_W$ downstream is not strictly determined physically. At different downstream streamwise locations, the so-called wake velocity $u_W$ changes, and the corresponding $p_W$ is not constant. Therefore, in some analyses it is more appropriate to use the downstream total pressure $p_W^0$, which does not vary with the specific streamwise location. Its expression is
\begin{align}
  p_W^0 &= p_H + \frac{1}{2}\rho u_a^2 \nonumber\\
        &= p_W + \frac{1}{2}\rho u_a^2 k_{23}^2.
  \label{eq:app-pw0}
\end{align}
The expression for the lateral compensation $F_{p,2}$ can be transformed into
\begin{align}
  \frac{F_{p,2}}{A}
    &= p_W^0\frac{1-k_{23}}{k_{23}} - \frac{1}{2}\rho u_a^2(1-k_{23}) \nonumber\\
    &= \frac{1-k_{23}}{k_{23}}\left[p_W^0 - \frac{1}{2}\rho u_a^2 k_{23}\right].
  \label{eq:Fp2-third}
\end{align}
We call the above the \textbf{third lateral pressure compensation formula}. It can be seen that even if stages 1 and 2 are fully determined and the total pressure of stage 3 remains unchanged, $F_{p,2}$ changes with the value of $u_W$ (through its dependence on $k_{23}$ in the above expression).

\subsection{Global Lateral Pressure Compensation}

Finally, the global lateral compensation force of the control volume comprising the two regions and three stages is
\begin{align}
  F_p = F_{p,1} + F_{p,2}
    &= p_\infty(1-k_{12})A + p_W\frac{1-k_{23}}{k_{23}}A \nonumber\\
    &\quad + \frac{1}{2}\rho u_\infty^2(1-k_{13})(1+k_{13}-2k_{12})A.
  \label{eq:Fp-global}
\end{align}

\textbf{Note that all expressions for the lateral compensation forces are derived using only the continuity, momentum, and energy (Bernoulli) equations.} This means that $F_p$, $F_{p,1}$, and $F_{p,2}$ are not independent of the conservation equations and cannot serve as independent equations to close the system. Physically, this is not surprising: the lateral compensation force is itself the macroscopic effect of the lateral pressure, which is part of the entire flow field; its distribution obeys no mechanism other than the three physical conservation laws.

The non-independence of the lateral compensation force can be seen from a simple rearrangement. Adding the global lateral compensation force to the pressure actions at the two flow cross-sections gives
\begin{align}
  F_p + p_\infty A_\infty - p_W A_W
    &= p_\infty A + \frac{1}{2}\rho u_\infty^2 A(1-k_{12})^2 \nonumber\\
    &\quad - p_W A - \frac{1}{2}\rho u_\infty^2 A(k_{12}-k_{13})^2 \nonumber\\
    &= p_G A + \rho u_a^2 A(1-k_{21}) \nonumber\\
    &\quad - p_H A - \rho u_a^2 A(1-k_{23}) \nonumber\\
    &= T + \rho u_a A(u_W-u_\infty).
  \label{eq:Fp-identity}
\end{align}
The above identity is precisely the global momentum equation \eqref{eq:global-momentum}, and is fully equivalent to it.

\section{Pressure Action Characteristics Upstream and Downstream of the Rotor}

For the stage-1 control volume, the \textbf{combined action of the upstream lateral compensation force and the upstream free-stream pressure} is
\begin{align}
  \widetilde{F}_{p,1}
    &= p_\infty A_\infty + F_{p,1} \nonumber\\
    &= p_\infty k_{12}A
       + (1-k_{12})A\left[p_\infty+\frac{1}{2}\rho u_\infty^2(1-k_{12})\right] \nonumber\\
    &= p_\infty A + \frac{1}{2}\rho u_\infty^2(1-k_{12})^2 A \nonumber\\
    &= p_\infty^0 A + \frac{1}{2}\rho u_\infty^2 k_{12}(k_{12}-2)A.
  \label{eq:Ftilde1-derived}
\end{align}
The resultant force $\widetilde{F}_{p,1}$ at the virtual boundary of the stage-1 control volume is always positive and monotonically decreases with $k_{12}$ (i.e., monotonically decreases with $u_a$ and monotonically increases with $a$), with the range $[p_\infty A, p_\infty^0 A)$. The range of $k_{12}$ is $(0,1]$. If the free-stream state and rotor area $A$ are fixed, this upstream resultant pressure force depends only on $k_{12}$. The upstream boundary resultant force can be nondimensionalized as follows:
\begin{equation}
  \frac{\widetilde{F}_{p,1}-p_\infty A}{\frac{1}{2}\rho u_\infty^2 A}
    = (1-k_{12})^2 \in [0,1).
  \label{eq:Ftilde1-nondim}
\end{equation}

For the stage-3 control volume, the \textbf{combined action of the downstream lateral compensation force and the downstream wake pressure} is
\begin{align}
  \widetilde{F}_{p,2}
    &= F_{p,2} - p_W A_W \nonumber\\
    &= \frac{1-k_{23}}{k_{23}}A\left[p_W-\frac{1}{2}\rho u_a^2(k_{23}-k_{23}^2)\right]
       - p_W k_{32}A \nonumber\\
    &= -\left[p_W A+\frac{1}{2}\rho u_a^2(1-k_{23})^2 A\right] \nonumber\\
    &= -\left[p_W^0 A+\frac{1}{2}\rho u_a^2(1-2k_{23})A\right] \nonumber\\
    &= T-\left[p_\infty^0 A+\frac{1}{2}\rho u_\infty^2 k_{12}^2(1-2k_{23})A\right].
  \label{eq:Ftilde2-derived}
\end{align}
The resultant force $\widetilde{F}_{p,2}$ at the virtual boundary of the stage-3 control volume is always negative and monotonically increases with $k_{23}$ (the absolute value of the resultant force monotonically decreases), with the range
\begin{equation}
  \left(-p_W^0 A-\frac{1}{2}\rho u_a^2 A,\,-p_W A\right].
  \label{eq:Ftilde2-range}
\end{equation}
If the free-stream state of stage 1 and rotor area $A$ are fixed, this downstream resultant pressure force depends not only on $k_{23}$ but also on the thrust $T$ and $k_{12}$. Together, $p_W^0$ and $u_a$ determine the baseline center of the downstream boundary resultant and the maximum radius of variation that $k_{23}$ can produce; that is, the upstream parameters set the range, while the downstream parameters determine the specific value. Similarly, the downstream boundary resultant can be nondimensionalized as follows:
\begin{equation}
  \frac{\widetilde{F}_{p,2}-(-p_W^0 A)}{\frac{1}{2}\rho u_\infty^2 A}
    = k_{12}^2(2k_{23}-1) \in (-k_{12}^2, k_{12}^2].
  \label{eq:Ftilde2-nondim}
\end{equation}

From the above formulas, once the free-stream parameters and the rotor operating velocity are specified, the upstream resultant force is fully determined. To make the upstream and downstream resultant forces of the control volume cancel exactly and achieve global pressure balance, one must find a matching $T$ and $k_{23}$ such that the magnitude of the downstream resultant force equals the upstream resultant force. For a given rotor thrust $T$, the total pressure $p_W^0$ of stage 3 is determined; it then suffices to find an appropriate $k_{23}$ satisfying the required range for the downstream resultant force.

However, when $T$ is too large, $p_W^0$ is too small, and no matter how $k_{23}$ is chosen, the downstream resultant force cannot cancel the upstream resultant force, so global pressure balance cannot be achieved. For any given $k_{12}$, the necessary condition for a thrust $T$ to admit a $k_{23}$ that achieves balance is
\begin{equation}
  p_W^0-\frac{1}{2}\rho u_a^2
    < p_\infty^0+\frac{1}{2}\rho u_\infty^2 k_{12}(k_{12}-2)
    \leq p_W^0+\frac{1}{2}\rho u_a^2.
  \label{eq:balance-necessary}
\end{equation}
which yields
\begin{equation}
  2k_{12}(1-k_{12}) < C_T \leq 2k_{12}.
  \label{eq:ct-bounds}
\end{equation}

\section{Range of Pressure Variation in Incompressible Flow}

Real atmospheric flow is compressible; incompressible flow is a simplified approximation to compressible flow at low Mach numbers. For compressible isentropic flow, the absolute pressure satisfies
\begin{equation}
  \frac{p^0}{p}
    = \left[1+\frac{\gamma-1}{2}\mathrm{Ma}^2\right]^{\frac{\gamma}{\gamma-1}}.
  \label{eq:isentropic}
\end{equation}
For small $\mathrm{Ma}$, a Taylor expansion about zero gives
\begin{equation}
  \frac{p^0}{p}
    \approx 1+\frac{\gamma}{\gamma-1}\frac{\gamma-1}{2}\mathrm{Ma}^2
    = 1+\frac{1}{2p}\rho u^2.
  \label{eq:incompressible-taylor}
\end{equation}
The above expression is the statement that total (stagnation) pressure is constant in incompressible flow. To satisfy it, engineering practice generally requires $\mathrm{Ma}<0.3$. For air, if $R_g=287\ \mathrm{J\,kg^{-1}\,K^{-1}}$ and $\gamma=1.4$, the corresponding pressure range is
\begin{equation}
  \frac{p^0}{p} < 1.065.
  \label{eq:pressure-range}
\end{equation}
Correspondingly, incompressible flow requires
\begin{equation}
  \frac{1}{2}\rho u^2 < 0.065p.
  \label{eq:dynamic-range}
\end{equation}

\section{Gaussian Distribution and Analytical Solution of the Poisson Equation}

For the simplified one-dimensional Poisson equation,
\begin{equation}
  \begin{cases}
    -p''(x)=f_T(x), & x\in(x_\infty,x_H),\\[2pt]
    p(x_G)=p_G,\quad p(x_H)=p_H.
  \end{cases}
  \label{eq:poisson-bvp}
\end{equation}
Solving the boundary-value problem gives the analytical solution
\begin{equation}
  p(x)=p_G+(p_H-p_G)\frac{x-x_G}{x_H-x_G}
    + \int_{x_G}^{x_H} G(x,s) f_T(s)\,\mathrm{d}s,
  \label{eq:poisson-solution}
\end{equation}
where the Green's function is
\begin{equation}
  G(x,s)=
  \begin{cases}
    \dfrac{(x-x_G)(x_H-s)}{x_H-x_G}, & x_G\leq x\leq s,\\[6pt]
    \dfrac{(s-x_G)(x_H-x)}{x_H-x_G}, & s\leq x\leq x_H.
  \end{cases}
  \label{eq:green}
\end{equation}
We obtain
\begin{equation}
  p'(x_G)=\frac{p_H-p_G}{x_H-x_G}
    + \frac{1}{x_H-x_G}\int_{x_G}^{x_H}(x_H-s) f_T(s)\,\mathrm{d}s.
  \label{eq:pG-gradient}
\end{equation}
The part of the above analytical solution associated with the thrust source term is determined by the thrust $T$; here, \textbf{different thrust distributions yield different pressure fields}. Suppose the body force corresponding to the thrust follows a Gaussian distribution:
\begin{equation}
  \psi(x)=\frac{1}{\sqrt{2\pi\sigma^2}}
    \exp\left[-\frac{(x-\mu)^2}{2\sigma^2}\right].
  \label{eq:gaussian}
\end{equation}
Then
\begin{equation}
  f_T(x)=\frac{T}{A}\psi'(x)
    = -\frac{T}{A}\frac{x-\mu}{\sigma^3\sqrt{2\pi}}
      \exp\left[-\frac{(x-\mu)^2}{2\sigma^2}\right].
  \label{eq:fT-gaussian}
\end{equation}
We obtain
\begin{align}
  p(x) &= p_G+(p_H-p_G)\frac{x-x_G}{x_H-x_G} \nonumber\\
       &\quad + \frac{T}{A}\left\{
         \Psi(x)-\Psi(x_G)
         - \frac{x-x_G}{x_H-x_G}\left[\Psi(x_H)-\Psi(x_G)\right]
       \right\},
  \label{eq:p-gaussian-solution}
\end{align}
where
\begin{equation}
  \Psi(x)=\int_{-\infty}^{x}\psi(s)\,\mathrm{d}s
    = \frac{1}{2}\left[1+\operatorname{erf}\left(\frac{x-\mu}{\sigma\sqrt{2}}\right)\right].
  \label{eq:Psi}
\end{equation}
We obtain
\begin{equation}
  p'(x_G)=\frac{T}{A}\left[
    -\frac{1}{x_H-x_G}
    -\psi(x_G)
    +\frac{\Psi(x_H)-\Psi(x_G)}{x_H-x_G}
  \right].
  \label{eq:pG-gradient-gaussian}
\end{equation}
Assuming that the static pressure in stage 1 upstream varies linearly, we obtain
\begin{equation}
  p_G=p_\infty+\frac{T}{A}\left[
    -\psi(x_G)
    +\frac{\Psi(x_H)-\Psi(x_G)-1}{x_H-x_G}
  \right](x_G-x_\infty).
  \label{eq:pG-gaussian}
\end{equation}
Actually, the total-pressure-conserving static pressure that varies linearly is obtained by solving a one-dimensional Laplace equation with zero source term, but the actual pressure-field distribution and the pressure gradient at the boundary are more complicated. Nevertheless, for the purpose of illustration, it is sufficient to solve the Laplace equation in stage 1 and the Poisson equation in stage 2 separately to determine the relation for $p_G$ from the spatial distribution of thrust.

\bibliographystyle{unsrtnat}
\bibliography{references}

\end{document}